\documentclass[12pt]{amsart}

\usepackage[dvipsnames]{xcolor}
\usepackage{amssymb,verbatim}
\usepackage{amsmath,amsfonts,enumitem,bm}
\usepackage[mathscr]{euscript} %
\usepackage{amsthm}
\usepackage{url}
\usepackage{graphicx} %
\usepackage{enumitem} %
\usepackage{hyperref} %
\hypersetup{colorlinks} %
\usepackage{bbm} %
\usepackage{bm} %
\usepackage{mathrsfs} %
\usepackage{cancel} %
\usepackage{ytableau} %
\usepackage{mathtools}
\usepackage{faktor} %
\usepackage{algorithm}
\usepackage{algorithmic}

\usepackage[colorinlistoftodos]{todonotes}

\RequirePackage{cleveref}
\usepackage{hypcap}
\hypersetup{colorlinks=true, citecolor=darkblue, linkcolor=darkblue}
\definecolor{darkblue}{rgb}{0.0,0,0.7}
\newcommand{\darkblue}{\color{darkblue}}

\definecolor{darkred}{rgb}{0.68,0,0}
\newcommand{\darkred}{\color{darkred}}

\definecolor{darkgreen}{rgb}{0,.38,0}
\newcommand{\darkgreen}{\color{darkgreen}}

\newcommand{\defn}[1]{\emph{\darkblue #1}}
\newcommand{\defna}[1]{\emph{\darkred #1}}

\newcommand{\defng}[1]{\emph{\darkgreen #1}}

\setlist[enumerate]{
	label=\textnormal{({\roman*})},
	ref={\roman*}}

\makeatletter
\def\th@plain{%
	\thm@notefont{}%
	\itshape %
}
\def\th@definition{%
	\thm@notefont{}%
	\normalfont %
}
\makeatother

\newtheorem{thm}{Theorem}[section]
\newtheorem{lemma}[thm]{Lemma}

\newtheorem*{claim*}{Claim}
\newtheorem{cor}[thm]{Corollary}

\newtheorem{prop}[thm]{Proposition}

\newtheorem{conv}[thm]{Convention}

\theoremstyle{definition}

\newtheorem{rem}[thm]{Remark}

\numberwithin{figure}{section}
\numberwithin{equation}{section}

\def\wh{\widehat}

\def\zz{\mathbb Z}
\def\nn{\mathbb N}
\def\cc{\mathbb C}

\def\ff{\mathbb F}

\def\fq{{\mathbb F}_q}

\def\sm{\smallsetminus}

\def\Ga{\Gamma}
\def\Om{\Omega}

\def\Si{\Sigma}

\def\ga{\gamma}
\def\si{\sigma}
\def\de{\delta}

\def\al{\alpha}
\def\be{\beta}

\def\cC{\mathcal C}

\def\cX{\mathcal X}

\def\<{\langle}
\def\>{\rangle}

\def\SL{ {\text {\sf SL} } }
\def\GL{ {\text {\rm GL} } }

\def\0{{\mathbf 0}}

\def\.{\hskip.06cm}
\def\ts{\hskip.03cm}

\def\diam{{\text {\rm diam}}}

\newcommand{\Aut}{\mathrm{Aut}}
\newcommand{\Fix}{\mathrm{Fix}}
\newcommand{\GEN}{\mathrm{\Upsilon}}

\def\.{\hskip.06cm}
\def\ts{\hskip.03cm}

\def\nin{\noindent}

\newcommand{\textsu}[1]{\textup{\textsf{#1}}}
\usepackage{indentfirst}
\DeclareTextSymbolDefault{\ae}{T1}

\newcommand{\ComCla}[1]{\textup{\textsu{#1}}}

\newcommand{\sharpP}{\ComCla{\#P}}
\newcommand{\SNP}{\ComCla{\#NP}}

\newcommand{\SAM}{\ComCla{\#AM}}

\newcommand{\GapP}{\ComCla{GapP}}

\newcommand{\GapPP}{\ComCla{GapP}_{\ge 0}}

\newcommand{\SIGMA}{\ensuremath{\Sigma^{{}}}}

\newcommand{\PI}{\ensuremath{\Pi^{{}}}}

\newcommand{\PPAD}{\ComCla{PPAD}}

\newcommand{\PPA}{\ComCla{PPA}}

\newcommand{\UP}{\ComCla{UP}}
\newcommand{\coUP}{\ComCla{coUP}}
\newcommand{\NP}{\ComCla{NP}}
\newcommand{\coNP}{\ComCla{coNP}}

\newcommand{\BPP}{\ComCla{BPP}}

\newcommand{\RP}{\ComCla{RP}}
\newcommand{\coRP}{\ComCla{coRP}}
\newcommand{\SPP}{\ComCla{SPP}}

\renewcommand{\P}{\ComCla{P}}
\newcommand{\CeqP}{\ComCla{C$_=$P}}

\newcommand{\PH}{\ComCla{PH}}
\newcommand{\CH}{\ComCla{CH}}
\newcommand{\PSPACE}{\ComCla{PSPACE}}

\newcommand{\FP}{\ComCla{FP}}
\newcommand{\PP}{\ComCla{PP}}
\newcommand{\QP}{\ComCla{QuasiP}}

\newcommand{\CAN}{\text{\sc CAN}}
\newcommand{\GI}{\text{\sc GI}}

\newcommand{\SAT}{\textsc{SAT}}

\newcommand{\AM}{\ComCla{AM}}
\newcommand{\coAM}{\ComCla{coAM}}
\newcommand{\MA}{\ComCla{MA}}

\def\SP{\sharpP}

\newcommand{\SpanP}{\ComCla{SpanP}}

\def\poly{{\P}}
\def\CEP{{\CeqP}}

\begin{document}

\title[Computational complexity of counting orbits]{Computational complexity of counting I.\\ Groups, graphs and orbits}

 \author[Igor Pak \. \and \. Sylvester W.\ Zhang]{Igor Pak$^\star$  \. \and \.  Sylvester W.\ Zhang$^\star$}

\makeatletter

\thanks{December 14, 2026}

\thanks{\thinspace ${\hspace{-.45ex}}^\star$Department of Mathematics,
UCLA, Los Angeles, CA 90095, USA} %
\thanks{\thinspace ${\hspace{-.45ex}}$Email: \ts \texttt{\{pak,sylvesterzhang\}@math.ucla.edu}}

\begin{abstract}
Motivated by questions about combinatorial interpretations, we study
the complexity of counting objects in the presence of symmetry.
Our main results concern counting orbits of finite group actions,
for which we give both upper and lower complexity bounds.
Further applications include conjugacy classes, double cosets,
group homomorphisms, representations over finite fields, and
Nielsen classes.
\end{abstract}

\maketitle

\section{Introduction}\label{s:intro}

\subsection{Foreword} \label{ss:intro-foreword}
In combinatorics, we are used to counting objects, and the art is to
find the best formula or the best algorithm that reveals the underlying
structure of these objects. In other areas, whenever nonnegative
integers appear, one often asks the \defn{inverse problem}:
\begin{center}
{\defna{Is there a combinatorial interpretation for these numbers?}}
\end{center}
Indeed, if there are combinatorial objects whose count gives these numbers,
the problem often becomes simpler, as powerful combinatorial tools can then be applied.

The key issue with this strategy is the ambiguity in the notions of ``combinatorial object''
and ``combinatorial interpretation''.  In \cite{Pak19} (see also \cite{IP22}),
the first author proposed a
computational complexity approach in which the objects are 0/1 sequences verifiable
in polynomial time, while combinatorial interpretations are $\SP$ functions that
count such objects.  Although these notions are quite broad and encompass most
standard examples, it was pointed out in \cite{Pak-OPAC} that more general
counting complexity classes are needed in certain exceptional cases.

This paper begins a systematic study of examples from combinatorics and
neighboring areas, aiming to place the corresponding counting functions
in more general counting complexity classes. We review both standard
and less familiar counting complexity classes, and then focus on counting
objects in the presence of symmetry.

We begin with three examples:
the number of orbits under finite group actions, the number of conjugacy
classes in finite groups, and the number of subgraphs up to isomorphism.
None of these counting functions naturally lies in~$\SP$, and their
complexity turns out to be surprisingly subtle.

Later in the paper,
we review a large collection of interrelated problems concerning the
enumeration of various types of subgraphs, subgroups, homomorphisms, etc.
We present these problems in separate sections as they are likely to
appeal to different audiences.
In each case, we obtain complexity upper bounds
leading to further questions and open problems.

\subsection{Orbits} \label{ss:intro-orbits}
Our first motivating example of a difficult counting function
is the \defn{number of orbits}, which is hard both mathematically \cite{BNV07,Kel03}
and computationally  \cite{Gol01}.  In enumerative combinatorics,
orbit counting is especially prominent, see e.g.\
Rota's \defng{twelvefold way} \cite[$\S$1.9]{Sta99},
and the classical \defng{P\'olya theory} \cite{PR87},
see also \cite{deB71,HP73}.

In computational complexity, orbit counting has received much attention.
Notably, Goldberg~\cite{Gol93} showed that counting the orbits of a permutation
group $G\subseteq S_n$ on the set $\{0,1\}^n$ of two-colorings is
$\SP$-hard under polynomial-time Turing reductions, see also~\cite{Jer95}.
Here $G$ is given by generators and acts by permuting the coordinates.\footnote{Of
course, the ordinary orbits of $G$ on its $n$ points can be counted in polynomial time.}
Furthermore, Goldberg and Jerrum \cite{GJ13} showed that this orbit-counting problem
is {\sf \#BIS}-hard to approximate.

We ask a very different question about counting orbits:
\defna{What exactly are they counting?}
To understand the problem, consider the following natural setting.
Let $G$ be a finite group acting on a finite set \ts $X\subseteq \{0,1\}^n$.
By \defn{Burnside's lemma}, we have the following formula for the number of orbits:
\begin{equation}\label{eq:intro-Burn}
|X/G| \ = \ \frac{1}{|G|} \.\cdot \. \#\big\{\ts(x,g)\in X\times G \, : \, g\cdot x = x\ts\big\}\ts.
\end{equation}
Under suitable encoding assumptions, $|X/G|\cdot|G|$ is in~$\SP$.\footnote{This
counting assertion requires unique polynomial-length encodings of group elements,
polynomial-time membership in~$G$ and~$X$, and a polynomial-time action;
see Section~\ref{s:present} and Theorem~\ref{t:orbits-perm}.}  In fact,
when \ts $G\subseteq S_N$ \ts is given as a permutation group, \ts $|G|$ \ts
is in $\FP$ (see Lemma~\ref{l:Sims}), and yet this division does not establish
that the number of orbits $|X/G|$ is in~$\SP$.  The following theorem summarizes
some consequences of our results:

\medskip

\nin
{\bf Theorem~A.} [Theorems~\ref{t:orbits-perm}, \ref{t:orbits-bb} and~\ref{t:succinct-orbits}] \.
{\em For permutation and matrix group actions with polynomial-time membership
in~$X$ and a polynomial-time action, the number of orbits \ts $|X/G|$ \ts is in~$\ts\SP^\NP$.
On the other hand, there is a family of succinctly represented permutation group actions,
specified by circuits for the generators with the number of orbits
\ts $|X/G|$ \ts \ts in~$\ts\SP^\NP$, and such that if \ts $|X/G|$ \ts is in~$\ts\SP$,
then the polynomial hierarchy collapses to the first level: \. $\PH=\NP$.}

\medskip

The first part places these counting problems in the complexity class
\ts $\SNP:=\SP^\NP$.  The second rules out a $\SP$ interpretation for
succinctly given actions unless $\PH$ collapses.  The two parts use different
input models, as explained in Remark~\ref{r:succinct-encoding}.
Many special cases do lie in~$\SP$, including orbit counts associated with
\emph{Fermat's little theorem} \cite[$\S$3.2]{Pak-OPAC}, see also~\cite[$\S$7.3]{IP22}.

For permutation groups, the first part is a straightforward consequence of
the Main Lemma~\ref{l:equivalence-counting}.  We prove the same result for
matrix groups, but the analysis is more involved.  In both cases, we use
technical results in computational group theory, developed back in the 1980s.
The second part is inspired by \cite{IP22,IPP24}, but uses a different
combinatorial approach.

\subsection{Conjugacy classes}\label{ss:intro-conj-classes}
For a finite group $G$, denote by $k(G)$ the \defn{number of conjugacy classes} \ts of~$G$.
After the order $|G|$, this is probably the most important parameter of a finite group,
heavily studied in a variety of settings, see e.g.\ \cite{CC11}
and~$\S$\ref{ss:finrem-conj-classes}.  Famously, the
\defng{Frobenius formula} \ts for the number of conjugacy classes
shows that \. $k(G)/|G|$ \. is the \defn{commuting probability}:
\begin{equation}\label{eq:intro-conj-classes}
\frac{k(G)}{|G|} \ = \ \frac{1}{|G|^2} \ \#\big\{\ts (g,h) \in G\times G \, : \, g \ts h \ts = \ts h \ts g \ts \big\}\ts,
\end{equation}
see e.g.\ \cite{Mac74,GR06}.  For permutation groups, this also gives
\ts $k(G)\cdot |G|\in\SP$.

Computing all conjugacy classes was part of the major effort towards the
classification of finite simple groups (CFSG).  An early practical algorithm
implemented by Sims for the Suzuki sporadic simple group
\. {\sf Suz} $ \subset S_{1782}\ts$ \ts gave
\ts $k(\textsf{Suz})=43$ \cite{Sims70}.
See e.g.\ \cite{CH06,Hul13} for more recent implementations for
computing conjugacy classes in permutation and matrix groups.

Recently, \cite[Thm~1.2]{Pak26} showed that computing $k(G)$ is
$\SP$-hard under polynomial-time Turing reductions for permutation groups.\footnote{This note
was fully written by AI while the authors were investigating the problem.}
Note that one can view conjugacy classes of $G$ as orbits of the
conjugation action of $G$ on itself,\footnote{The conjugation action is
defined as \. $g: h \to g^{-1}hg$.} making it easier to prove complexity
upper bounds.  The following theorem summarizes some consequences of
our results in this case:

\medskip

\nin
{\bf Theorem~B.} [Theorems~\ref{t:cc-perm},~\ref{t:cc-canonization} and~\ref{t:cc-bb}] \.
{\em For permutation and matrix groups, the number of conjugacy classes \ts $k(G)$ \ts
is in~$\ts\SP^\NP$.  For permutation groups, the same holds for the number \ts $k_v(G)$ \ts
of conjugacy classes of size~$v$.  For matrix groups, we have \ts $k_v\in \SAM\subseteq \#\Sigma_2$.
Furthermore, for permutation groups we have \ts $k,k_v\in \SP^{\CAN}$, where
$\CAN$ is the string canonization oracle, see~$\S$\ref{ss:def-GI}.
Finally, for solvable permutation groups, we have \ts $k,k_v\in \SP$.
}

\medskip

Babai's quasipolynomial-time canonization theorem~\cite{Bab19} 
gives \ts $k,k_v\in\SP^\QP$. 
If string canonization is computable in polynomial time, both functions
belong to~$\SP$.  It remains open whether \ts $k\in\SP$ \ts for
general permutation groups.

\subsection{Induced Hamiltonian subgraphs}\label{ss:intro-Ham}
For a simple connected graph \ts $G=(V,E)$, denote by \ts $\rho(G)$ \ts
the \defn{number of induced Hamiltonian subgraphs} \ts of~$G$. Similarly,
denote by \ts $\xi(G)$ \ts the number of \defn{nonisomorphic} \ts
induced Hamiltonian subgraphs of~$G$. In other words, in~$\xi$ we
are counting induced Hamiltonian subgraphs up to isomorphism.
The following theorem summarizes some consequences of
our results in this case:

\medskip

\nin
{\bf Theorem~C.} [Theorems~\ref{t:induced-subgraphs-HC} and~\ref{t:nonisom-Ham}] \.
{\em For both induced Hamiltonian subgraph counting functions,
we have: \. $\rho, \xi \in \SP^\NP$.  Furthermore, if \ts $\rho \in \SP$, then
\ts $\NP\subseteq\SPP$.  Additionally, if \.  $\xi \in \SP$, then
\ts $\NP=\UP$.
}

\medskip

As in Theorem~A, these results suggest that $\SNP$ is a much better fit for
these counting problems, since these numbers of induced Hamiltonian subgraphs
likely do not have a combinatorial interpretation (in the sense of~$\SP$).
Indeed, it is widely believed that \ts $\UP\neq\NP$, see e.g.\
\cite[p.~130]{HH88} for an even stronger conjecture.
Similarly, the noncontainment \. $\NP\not\subseteq\SPP$ \. was explicitly
conjectured in~\cite[$\S$6.2]{ABM21}.

\smallskip

\subsection{Discussion} \label{ss:intro-disc}
We pursue two goals in this paper and in two followup papers \cite{PZ2,PZ3}.
The first goal is to find the right complexity classes for many
natural combinatorial counting functions that lie outside~$\SP$ or whose
membership in~$\SP$ does not follow immediately from the definition.
The second goal is to show that many such functions are indeed not in~$\SP$,
thus justifying the study of these complexity classes.

For the first goal, we adopt \emph{Toda's counting classes} \ts $\#\cdot \cC$,
see~$\S$\ref{ss:CS-two-approaches}, where \ts $\cC\subseteq\PH$ \ts is a class
of decision problems in the polynomial hierarchy.  Here we are counting
``combinatorial objects'' which are verifiable in~$\cC$.
Note that $\SP$ is a special case, where $\cC=\P$.
The more traditional \emph{Valiant counting hierarchy} also starts with
\ts $\SP$, followed by the much more powerful class~$\SP^{\PP}$.
By Toda's theorem, this class already contains all Toda's classes: \.
$\#\cdot \PH \subseteq \SP^{\PP}$.  From a combinatorial point
of view it is also intuitively clear that \ts $\SP^{\PP}$ \ts cannot
be a ``combinatorial interpretation'', since here you are counting
objects whose verification requires further counting.

For the second goal, we systematically go over many functions
counting objects in the presence of symmetry: subgraphs, subgroups, etc.  In this
paper, we only consider results with relatively short and accessible proofs.
The examples let the reader become accustomed to our approach.
Their simplicity also helps with the lower bounds: in several cases described above we obtain remarkably simple
proofs that our counting functions are not in~$\SP$ under various complexity
assumptions.  This is in sharp contrast with the technical papers \cite{IP22,IPP24}
mentioned above and the different but still technical approach in
\cite{CP-AF,CP-SY}.  We refer to \cite{CP-coinc} for an accessible introduction.

\smallskip

Apart from the rational counting classes introduced in Section~\ref{s:positive},
we work with established complexity classes.
The paper is written by combinatorialists for combinatorialists interested
in a formal approach to counting.  We include background on computational
complexity to guide the reader, while keeping the proofs brief and
omitting details that are easy to reconstruct.

\subsection{Paper structure} \label{ss:intro-structure}
In Section~\ref{s:def}, we give basic definitions, notation and a very
brief background on graph isomorphism.  In the lengthy Section~\ref{s:CS},
we review standard complexity classes and relationships between them.
We employ ``satanic notation'' \cite{HV95} to denote Toda's counting
classes, and make a special effort to relate these classes to Valiant's
counting classes, with the goal of using this section as a reference for
followup papers \cite{PZ2,PZ3}.  In Section~\ref{s:obs} we give some basic
observations and prove the Main Lemma~\ref{l:equivalence-counting}.

In Section~\ref{s:ex} we present a number of examples of counting
subgraphs, emphasizing Hamiltonian subgraphs.  The goal of this section
is to help the reader become familiar with the setting.
After reviewing group presentations in Section~\ref{s:present}, we study
orbits, conjugacy classes and subgroups in Sections~\ref{s:groups}--\ref{s:further}.
In Sections~\ref{s:groups-hom}--\ref{s:nielsen}, we discuss homomorphisms, double cosets,
linear representations and Nielsen equivalence.  We conclude with new rational
complexity classes in Section~\ref{s:positive}, and final remarks
in Section~\ref{s:finrem}.

\medskip

\medskip

\section{Basic definitions, notation and background} \label{s:def}

\subsection{Basic notation} \label{ss:def-basic}
We use \ts $\nn=\{0,1,2,\ldots\}$ \ts and \ts $[n]=\{1,\ldots,n\}$.
We write \ts $S_n$ \ts for the \emph{symmetric group}, and \ts $\GL(n,\ff_q)$ \ts
for the \emph{general linear group} \ts over the field with $q$ elements.

\subsection{Graphs} \label{ss:def-graphs}
Unless stated otherwise, graphs \ts $G=(V,E)$ \ts are \defn{simple},
i.e.\ undirected without loops or multiple edges.  For a subset of vertices
\ts $S\subseteq V$, the corresponding \defn{induced subgraph} is defined
as \ts $G|_S=(S,E(S))$, where $E(S)$ consists
of all edges of~$G$ with both endpoints in~$S$.

\subsection{Graph isomorphism and canonization}\label{ss:def-GI}
The decision problem \ts {\sc GraphIsomorphism} (GI) asks whether two finite graphs
admit a bijection of their vertex sets preserving adjacency.
For graphs on $n$ vertices, Babai~\cite{Bab16} gave a deterministic
algorithm running in time \ts $n^{O((\log n)^c)}$ \ts for an absolute constant~$c$.
See also the recent preprint~\cite{HJ26} for an algorithm with~$c=1$.\footnote{In
Gasarch's 2019 poll, $70\%$ of the respondents classified as experts expected
\ts {\sc GraphIsomorphism} $\in\P$ \cite[$\S$3]{Gas19}. The poll predates recent advances in
AI-assisted mathematical research, which may accelerate progress on this problem.
Their effect on expert opinion is unclear.}
Babai's later \emph{canonization theorem} \ts gives a
quasipolynomial-time choice of one labeled graph in each
isomorphism class~\cite[Cor.~2.3]{Bab19}.

We will use the more general string version.  A binary string on a
finite ordered set~$\Om$ is a function $a:\Om\to\{0,1\}$.
A permutation group~$H$ on~$\Om$ acts on these strings by
$(h\cdot a)(u)=a(h^{-1}(u))$.
A \defn{canonical form} for this action is a map
$\operatorname{Can}_H$ which takes each string to a string in
the same~$H$-orbit and is constant on every orbit.
When~$H$ is given by explicit generators, such a map is computable
uniformly in quasipolynomial time by~\cite[Thm~2.2]{Bab19}.
Fix one such algorithm.  We write $\CAN(H,a)=\operatorname{Can}_H(a)$
for its output, with the ordered domain, a generating list for~$H$,
and the string~$a$ given explicitly.  The chosen algorithm is fixed
throughout the paper.  Whenever we compare canonical forms for the
same group, we use the same ordered domain and generating list.
The canonical string need not be the
lexicographically least string in its orbit.

We use $\GI$ for the decision oracle for graph isomorphism, and
$\CAN$ for this function oracle, which returns a canonical string.
For~$S_n$, use the generating list of adjacent transpositions
$(1\,2),\ldots,(n-1\,n)$, which is empty for $n\le1$.
Encoding a graph on~$[n]$
by its edge indicator on $\binom{[n]}{2}$ and using the induced generating
list gives a canonical labeled graph on~$[n]$, denoted by
$\operatorname{Can}(G)$.  Graphs of different orders are rejected directly;
for graphs of the same order, two $\CAN$ queries decide isomorphism by
comparing these canonical forms.  We refer to \cite{BL83,MP14} for background on
canonical forms and canonical labelings of graphs.

Finally, for a simple graph \ts $G=(V,E)$ \ts on $n=|V|$ vertices, let \ts $\Aut(G)$ \ts be its
group of automorphisms.  Then the number of automorphisms \. $|\Aut(G)|$
is in~$\SP\ts$:
$$
|\Aut(G)| \ = \ \#\big\{\pi: V\to V \ \text{bijective} \ : \
\pi(G) = G \big\}.
$$
One can think of the number of automorphisms as a counting version of~$\GI$.
Mathon~\cite{Mat79} proved that computing $|\Aut(G)|$ is polynomial-time
Turing equivalent to $\GI$.  In particular,
$$
G\longmapsto|\Aut(G)|\quad\text{belongs to}\quad\FP^{\GI}\cap\SP.
$$
Therefore, the decision problem $[|\Aut(G)|>^?t]$, with $t$ in binary, is 
in~$\P^{\GI}\subseteq\QP$.

\smallskip

\subsection{Group properties} \label{ss:def-groups}
We refer to \cite{Isa08} for background on finite groups.
A finite group \ts $G$ \ts is \defn{abelian} if $gh=hg$ for all $g,h\in G$.
For a prime~$p$, it is a \defn{$p$-group} if $|G|=p^a$ for some $a\in\nn$.
A \defn{Sylow $p$-subgroup} of~$G$ is a subgroup whose order is the
largest power of~$p$ dividing~$|G|$.
The \defn{exponent} of~$G$ is the least positive integer~$e$ such that
$g^e=1$ for every~$g\in G$.

For subgroups $H,K\le G$, let $[H,K]$ be the subgroup generated by
$h^{-1}k^{-1}hk$ for $h\in H$ and $k\in K$.
The \defn{lower central series} is defined by
$\gamma_1(G)=G$ and $\gamma_{i+1}(G)=[\gamma_i(G),G]$.
The group~$G$ is \defn{nilpotent} if $\gamma_{c+1}(G)=\{1\}$ for some
$c\in\nn$; the least such~$c$ is its \defn{nilpotency class}.
The \defn{derived series} is defined by $G^{(0)}=G$ and
$G^{(i+1)}=[G^{(i)},G^{(i)}]$.
The group~$G$ is \defn{solvable} if this series reaches
the trivial group~$\{1\}$.

\medskip

\section{Complexity background} \label{s:CS}

We review the complexity classes used in the paper and their
relationships, to guide readers unfamiliar with the notation.
We refer to \cite{AB,Gold,Vio27} for a detailed introduction.

\subsection{Standard complexity classes}\label{ss:standard-classes}
We assume familiarity with \ts $\poly$, \ts $\NP$ \ts and \ts $\coNP$,
as well as randomized complexity classes  \ts $\RP$, \ts $\coRP$ \ts
and \ts $\BPP$. The \defn{polynomial hierarchy} is
$$
\PH \ := \ \bigcup_{k\ge0}\. \SIGMA_k
\ = \ \bigcup_{k\ge0}\. \PI_k\,,
$$
where \. $\Sigma_0=\Pi_0=\P$, \. $\Sigma_1=\NP$, \. $\Pi_1=\coNP$,
\. $\Sigma_{k+1}=\NP^{\Sigma_k}$, and $\Pi_k$ consists of the
complements of languages in~$\Sigma_k$.

We write \ts $\QP$ \ts for decision problems solvable in
deterministic \defn{quasipolynomial time}, i.e.\ in time
$2^{O((\log N)^c)}$, where~$N$ is the input length and $c\ge1$
is a fixed constant depending on the algorithm.
Babai's deterministic algorithm places \ts {\sc GraphIsomorphism} \ts
in this class, see~$\S$\ref{ss:def-GI}.

The class~$\PP$ consists of languages recognized by a polynomial-time
nondeterministic machine with a fixed polynomial number of binary choices,
such that at least half of its paths accept on a {\it Yes} instance
and fewer than half accept on a {\it No} instance.
The \defn{counting hierarchy} \ts $\CH$ \ts is the union of
$ {\sf C_0P}=\P$ and $ {\sf C_kP}=\PP^{{\sf C_{k-1}P}}$ for $k\ge1$;
thus $ {\sf C_1P}=\PP$ and $ {\sf C_2P}=\PP^\PP$.
Despite its name, $\CH$ contains decision problems.
Computing $\SP$ functions and deciding $\PP$ languages are
polynomial-time Turing equivalent; binary search gives the
reduction from counting to decision.

The class~$\UP$ consists of languages accepted by
\defn{unambiguous} polynomial-time nondeterministic machines,
with at most one accepting computation on each input.
The class~$\coUP$ consists of their complements, and
$\P\subseteq\UP\subseteq\NP$.

The class~$\AM$ is defined by bounded-error
\emph{Arthur--Merlin protocols}.\footnote{The class~$\AM$ and a closely related class
$\MA$ were defined in \cite{BM88}, motivated by computational group theory problems
similar to those discussed here.  }
A polynomial-time verifier sends polynomially many uniformly random
bits and receives a polynomial-length answer.
On a {\it Yes} instance, some prover makes it accept with probability
at least $2/3$; on a {\it No} instance, every prover has acceptance
probability at most $1/3$.
The class~$\coAM$ consists of the complements of languages in~$\AM$.
We use the standard inclusions~\cite{BM88}
\begin{equation}\label{eq:AM-inclusions}
\NP\. \subseteq\. \AM\. \subseteq\.\Pi_2\,,
\qquad
\coNP\. \subseteq\. \coAM\. \subseteq\.\Sigma_2\,.
\end{equation}
We also recall the bounded-error inclusion
\begin{equation}\label{eq:BPP-PH}
\BPP\ \subseteq\ \Sigma_2\cap\Pi_2\,.
\end{equation}
Both $\AM$ and $\coAM$ are closed under conjunction and disjunction.
For every polynomial~$q$, we also have
\begin{equation}\label{eq:AM-closure}
R\in\AM
\quad\Longrightarrow\quad
\big[\exists x\in\{0,1\}^{q(|y|)}:\ R(x,y)\big]\in\AM.
\end{equation}
Indeed, amplify soundness below $2^{-q(|y|)}/3$ and take a union
bound over~$x$.  The prover supplies~$x$ with its answer;
fixing a valid~$x$ preserves completeness.

\subsection{Standard counting complexity classes}\label{ss:CS-count}
We use $\FP$ for integer-valued functions computable in
polynomial time, and $\SP$ for functions counting the accepting paths
of a nondeterministic polynomial-time machine.
For example, {\sc \#3SAT} is $\SP$-complete via
\emph{parsimonious reductions}, which preserve the count,
while {\sc \#2SAT} is $\SP$-complete via \emph{Turing reductions}.

For $f,g\in\SP$ and an integer~$k$ given in binary, we have
\begin{equation}\label{eq:PP-comparisons}
\big[f\le^? k\big]\in\PP,
\qquad
\big[f\ge^? g+k\big]\in\PP.
\end{equation}
For instance, comparing the numbers of satisfying assignments of
two {\sc 3SAT} formulas is in~$\PP$.

For a fixed decision oracle or a fixed function oracle~$A$ with
polynomial length outputs, class $\FP^A$ consists of functions computed by
deterministic polynomial-time machines with access to~$A$.
The class $\SP^A$ counts accepting paths of nondeterministic
polynomial-time machines with the same access.
Queries may be adaptive, and writing queries and reading answers
counts toward the polynomial running-time bound.
In particular, a $\GI$ query returns one bit, whereas a $\CAN$ query
returns the canonical string defined in~$\S$\ref{ss:def-GI}.
The notation $\P^A$ and $\NP^A$ has the corresponding decision meaning.

Let \ts $\GapP:=\SP-\SP= \{f-g \, : \, f,g\in\SP\}$.
Similarly, let \ts $\CEP$ \ts be the class of decision problems \ts $[f=^?g]$,
where \ts $f,g\in \SP$.
For a language~$L$, let $\chi_L$ be its characteristic function,
equal to~$1$ on~$L$ and~$0$ off~$L$.  It is known that
\begin{equation}\label{eq:SPP}
L\in\SPP\quad\Longleftrightarrow\quad\chi_L\in\GapP,
\end{equation}
see~\cite{FFK94}.
Composing a $\GapP$ function with a polynomial-time map preserves
$\GapP$, so $\SPP$ is closed under polynomial-time many-one reductions.

Finally, for a class \ts $\cC$, we use \ts $\cC_{\ge 0}$ \ts and \ts
$\cC_{>0}$ \ts for nonnegative and positive functions in the class,
e.g.\ \ts $\GapP_{\ge 0}$ \ts and \ts $\FP_{>0}\ts$.

\subsection{Two approaches to counting}\label{ss:CS-two-approaches}
We distinguish Valiant's more standard oracle approach from Toda's
approach, which we use throughout.  The former allows oracle queries,
while the latter is more natural combinatorially.
Our notation follows~\cite{HV95}.

\smallskip

\nin
{\bf\defng{Valiant's approach}}, see \cite{Val79}.
For a class~$\cC$ of decision problems, define
$\#\cC:=\bigcup_{A\in\cC}(\SP)^A$.
An oracle and its complement have the same computational power,
so $\#\NP=\#\coNP$.
We call $\#{\sf C_kP}$ \emph{Valiant's counting classes} and
$\#\CH=(\SP)^\CH$ \defn{Valiant's counting hierarchy}.
Its functions are nonnegative, but its oracles are very powerful;
in particular, $(\FP^\CH)_{\ge 0}=\#\CH$.

\smallskip

\nin
{\bf\defng{Toda's approach}}, see \cite{Toda91}.
For a class~$\cC$, let $\#\cdot\cC$ consist of the functions
$$
f(y)=\#\{x\in\{0,1\}^{q(|y|)}:\ R(x,y)\},
$$
where $q$ is a polynomial and $R$ is a $\cC$-computable predicate.
All tuples, sets and certificates below have fixed binary encodings
of polynomially bounded length, with unique padding when needed;
we order these encodings lexicographically.
In particular, $\#\cdot\QP$ allows quasipolynomial verification
time but retains polynomial witness length.
We call $\#\cdot\Sigma_k$ and $\#\cdot\Pi_k$
\defn{Toda's counting classes}, and their union
\defn{Toda's counting hierarchy}:
$$
\#\cdot\PH
\ = \ \bigcup_k\ \#\cdot\Sigma_k
\ = \ \bigcup_k\ \#\cdot\Pi_k\ts.
$$

\smallskip

{\small
\begin{rem}
Another relevant class is $\SpanP$, whose functions count distinct
outputs of accepting paths of an $\NP$ machine.
It was defined in~\cite{KST89} in the context of graph isomorphism,
and satisfies $\SpanP=\#\cdot\NP$, see~\cite{MTV94} and references therein.
\end{rem}
}

\subsection{Relationships between classes}\label{ss:counting-classes}
We refer to \cite{Toda91,HV95,DHK05} for background.
The oracle definitions give
\begin{equation}\label{eq:cC}
\#\cdot\cC\, \subseteq\, \#\cC\, =\, \#\cdot\P^\cC\ts.
\end{equation}
For a fixed oracle~$A$, the same argument gives
$\SP^A=\#\cdot\P^A$.  Indeed, a counted string records the nondeterministic
choices, and a deterministic oracle computation verifies acceptance.
For the oracles used here, this gives
\begin{equation}\label{eq:canonization-counting}
\begin{gathered}
\SP^{\GI}=\#\cdot\P^{\GI},\qquad
\SP^{\CAN}=\#\cdot\P^{\CAN},\\
\SP^{\GI}\ \subseteq\ \SP^{\CAN}\ \subseteq\
\#\cdot\QP\ =\ \SP^\QP.
\end{gathered}
\end{equation}
Indeed, $\GI$ reduces to $\CAN$, and the fixed $\CAN$ function is
computable in quasipolynomial time.  Simulating polynomially many
quasipolynomial-time queries of polynomial length remains
quasipolynomial, so $\P^\QP=\QP$.

Moving up in the hierarchy, for $k\ge1$, we have:
\begin{equation}\label{eq:counting-levels}
\#\cdot\Sigma_k\, \subseteq\, \#\Sigma_k
\, =\, \#\cdot\P^{\Sigma_k}\, =\, \#\cdot\Pi_k\ts.
\end{equation}
In particular, we have \.  $\#\cdot\PH=\#\PH$ \. and
\begin{equation}\label{eq:NP-counting}
\#\cdot\P \, = \, \SP\.,\qquad
\#\cdot\NP\, \subseteq\, \#\cdot\coNP
\ =\ \#\NP\, =\, \#\cdot\P^\NP\ts.
\end{equation}

For \. $\#\NP\subseteq\#\cdot\coNP$, encode each accepting computation
together with its oracle answers and the lex-smallest witnesses for
positive answers.  Correctness of negative answers and minimality
of positive witnesses are $\coNP$ conditions, and the encoding is unique.
The converse follows by querying the complement of a $\coNP$ predicate.
Likewise, attaching the lex-smallest certificate to each counted object
gives $\#\cdot\NP\subseteq\#\cdot\coNP$; this is the argument
underlying~\cite[Lemma~4.3]{KST89}.

The oracle conventions, \eqref{eq:AM-inclusions} and
\eqref{eq:counting-levels} also give
\begin{equation}\label{eq:coAM-counting}
\#\cdot\coAM\ \subseteq\ \#\coAM
\ =\ \#\AM\ =\ \#\cdot\P^\AM\ \subseteq\ \#\cdot\Pi_2\,.
\end{equation}
The least-certificate argument above does not give
$\#\cdot\coAM=\#\AM$.

{\small
\begin{rem}\label{rem:Toda-chain}
The relations above give the useful chain
\begin{equation}\label{eq:Toda-chain}
\#\cdot\P\ \subseteq\ \#\cdot\NP\ \subseteq\ \#\cdot\coNP
\ \subseteq\ \#\cdot\coAM\ \subseteq\ \#\cdot\Sigma_2
\ \subseteq\ \#\cdot\Pi_2\ \subseteq\ \ldots\,.
\end{equation}
Also,
\begin{equation}\label{eq:NP-coNP-counting}
\#\cdot\NP=\#\cdot\coNP
\quad\Longleftrightarrow\quad
\NP=\coNP\ts,
\end{equation}
which makes duality more natural in Toda's setting.
\end{rem}
}

\subsection{Consequences of class equalities}\label{ss:class-collapses}
If $\NP=\coNP$, guessing oracle answers and certificates for both
positive and negative answers gives $\Sigma_2=\NP$.
Induction treats higher levels, see~\cite[$\S$5.2]{AB}.
Using \eqref{eq:AM-inclusions} and the same counted strings with
predicates in the equal decision classes gives
\begin{equation}\label{eq:NP-coNP-collapse}
\PH\. = \. \AM \. = \. \coAM\. = \. \NP \. = \. \coNP,
\qquad
\#\cdot\PH\. = \. \#\cdot\NP\. = \. \#\cdot\coNP.
\end{equation}

In a different direction, unambiguity gives:
\begin{equation}\label{eq:UP-counting}
\#\cdot\UP \, = \, \SP \qquad \text{and}
\qquad
\NP\, = \, \UP\quad\Longleftrightarrow\quad\#\cdot\NP\, = \, \SP.
\end{equation}
For the first equality, guess a counted string and run its
unambiguous verifier: each valid string gives exactly one accepting
computation.  The reverse inclusion uses $\P\subseteq\UP$.
The equivalence follows by applying this equality in one direction
and considering characteristic functions of $\NP$ languages in the other.

Combining these observations, we obtain
\begin{equation}\label{eq:counting-collapse}
\#\cdot\coNP\. \subseteq\. \SP
\quad\Longleftrightarrow\quad
\NP\. = \. \coNP\. = \. \UP
\quad\Longleftrightarrow\quad
\#\cdot\PH\.=\.\SP.
\end{equation}
Indeed, if $\#\cdot\coNP\subseteq\SP$, every $\coNP$ characteristic
function is in~$\SP$; its counting machine is unambiguous.
Thus $\coNP\subseteq\UP\subseteq\NP$, and taking complements gives
$\NP=\coNP=\UP$.
Under these equivalent conditions, $\PH=\UP=\coUP$, and every level
of Toda's counting hierarchy coincides with~$\SP$.
The equivalence involving $\#\cdot\coNP$ also follows from
\cite[Thms~4.9 and~4.11]{KST89}, using the translation
\eqref{eq:NP-counting}.

\medskip

\section{Basic observations}\label{s:obs}

In this section, we prove several simple lemmas on the counting classes
of combinatorial and group-theoretic problems.  These lemmas are
essentially observations that will be used throughout the paper.

\smallskip

\subsection{Valiant's counting classes}\label{ss:obs-Valiant}
Recall that $\GapP=\{f-g:f,g\in\SP\}$.
Famously, Schubert and Kronecker coefficients are
in $\GapP$, as are many other
structure constants \cite{Pak-OPAC,PR-signed}.
The following result shows that these are also in the Valiant
counting hierarchy $\#\CH$.

\smallskip

\begin{lemma}\label{p:GapP}
Let \. $\GapPP$ \. be the set of nonnegative functions in $\GapP$.  Then
$$
\GapPP \subseteq \#\cdot\PP\ts.
$$
\end{lemma}

\begin{proof}
Let \ts $f,g\in \SP$ \ts with $f-g\in \GapPP\ts$.  Choose a polynomial
$p$ such that $f(y)<2^{p(|y|)}$ on every input~$y$.  Suppressing the input, we have
$$
f-g \. = \. \#\{a\in\nn\.:\. a<2^{p(|y|)},\ f>g+a\} \. \in \. \#\cdot\PP,
$$
as desired, using~\eqref{eq:PP-comparisons}.
\end{proof}

\smallskip

Observe that for $f=\#3\SAT(\Phi)$ and $g=\#3\SAT(\Psi)$,
we have $(f-g)^2\in \GapPP$. Now, in contrast with the lemma,
we have:  $(f-g)^2 \notin \#\cdot \PH$ unless $\PH$
collapses, by the argument of \cite[Prop.~2.3.1]{IP22}.
The results in \cite{IP22} give related
non-membership results in~$\SP$ for a large class of nonnegative
integer-valued polynomial expressions, under various complexity assumptions
or relative to suitable oracles.

\smallskip

\begin{lemma}\label{p:half}
Let \. $\SP_{\frac{1}{2}}$ \. be the set of functions $f/2$, where $f\in \SP$ is even-valued.  Then
$$
\SP_{\frac{1}{2}} \subseteq \#\cdot\PP\ts.
$$
More generally, if $f,g\in \SP$, $g>0$, and \ts $f/g\in \nn$ \ts on all
instances, then $f/g \in \#\cdot\PP$.
\end{lemma}

\begin{proof}
Choose $p$ with $f(y)<2^{p(|y|)}$.  Since $f/g$ is a nonnegative integer,
$$
\frac{f}{g} \, = \, \#\{a\in\nn\.:\. a<2^{p(|y|)},\ f>ag\}
\, \in \, \#\cdot\PP.
$$
The comparison is in~$\PP$ by~\eqref{eq:PP-comparisons}, since multiplying
a $\SP$ function by the binary integer~$a$ preserves~$\SP$.
The first assertion follows by setting $g=2$.
\end{proof}
\smallskip

A typical example of exact division is $\frac{1}{6}$ times the
number of proper $3$-colorings of a graph with at least one edge.  It is in $\SP$
by taking the lex-smallest coloring in each orbit under permutation of the three colors;
every orbit has size six, see \cite[Ex.~1.2(3)]{IP22}.
Another example is $\frac{1}{2}$ times the number of Hamiltonian
cycles containing a given edge in a cubic graph.
By Smith's theorem this number of cycles is even, so the function lies in \ts
$\SP_{\frac{1}{2}}\.,$ see \cite[Ex.~1.3(4)]{IP22} and references therein.
Whether it is in $\SP$ is open, conjecturally not \cite[Conj.~3.1]{Pak-OPAC}.

In \cite{IP22}, we investigate various \emph{half-counting} problems associated
with classes $\PPA$, $\PPAD$, etc.  All these problems lie in the class~$\SP_{\frac{1}{2}}$.
Some of these half-counting problems have oracle
separations from $\SP$, see e.g.\ \cite[Thm~8.7.1]{IP22}.

\smallskip

\subsection{Toda's counting classes} \label{ss:obs-Toda}
Most of the examples below are based on the following simple lemma and its
extension in the remark below.

\smallskip

\begin{lemma}[{\rm Main lemma}{}]\label{l:equivalence-counting}
Let $p$ be a polynomial, and let $X_y\subseteq\{0,1\}^{p(|y|)}$ be a
family of finite sets whose membership predicate is in~$\NP$.
Let $E_y$ be an equivalence relation on~$X_y$; all predicates include
$y$ as part of the input.  If $E_y$ is in~$\NP$, then
$$
y\longmapsto |X_y/E_y|\quad\text{belongs to}\quad\#\cdot\coNP.
$$
If $E_y$ is in~$\AM$, the same function belongs to~$\#\cdot\coAM$.
\end{lemma}

\begin{proof}
Let $R(y,x,c)$ be a polynomial-time verifier for $x\in X_y$, with
certificates of fixed polynomial length.  Count pairs $(x,c)$ satisfying
$R(y,x,c)$ and the following two conditions:
$$\left\{\,
\begin{aligned}
&\text{there is no } \ \, c'<_{\text{lex}}c \ \, \text{ with } \ \, R(y,x,c')\ts,\\
&\text{there is no } \ \, z<_{\text{lex}}x \ \, \text{ with  \ \, }z\in X_y
  \, \text{ and } \, xE_yz\ts.
\end{aligned}\right.
$$
Failure of the first condition is in~$\NP$.  Failure of the second is
in~$\NP$ when $E_y\in\NP$.  Similarly, failure of the second condition
is in~$\AM$ when \ts $E_y\in\AM$,
since $\NP\subseteq\AM$, and $\AM$ is closed under conjunction
and existential quantification over polynomial-length strings,
see~\eqref{eq:AM-inclusions} and~\eqref{eq:AM-closure}.
Note that each class contributes exactly one pair: its least element
and that element's least certificate.  This implies the result.
\end{proof}

{\small
\begin{rem} \label{rem:predicate}
Both conclusions remain valid when counting only equivalence classes whose elements
satisfy an additional predicate $Q(y,x)$, provided
$Q(y,x)=Q(y,x')$ whenever $xE_yx'$.  In other words,
we are assuming that either every element of an equivalence class
satisfies $Q$ or none does.  For the $\#\cdot\coNP$ bound, require
$Q\in\coNP$, and for the $\#\cdot\coAM$ bound require $Q\in\coAM$.
The proof above extends to this case.
Indeed, since $Q$ has the same value on every
element of a class, conjoining it with the counting predicate retains
exactly one pair for each selected class.
\end{rem}
}

\medskip

\section{Graphs and subgraphs}\label{s:ex}

We give examples of subgraph counting problems and prove Theorem~C
stated in the Introduction.  The presentation is mostly self-contained and
illustrates the definitions and notation.  Readers may find it helpful
to start here before proceeding to the group-theoretic examples.

\smallskip

\subsection{Connected components}\label{ss:ex-cc}
Let $\cC(G)$ denote the set of connected components of~$G$.  Clearly,
$\cC(G)$, as a set partition of~$V$, can be computed in poly-time.
Denote by $\zeta(G)$ the number of nonisomorphic connected components.
Then $\zeta(G)\le|\cC(G)|\le|V|$.
An isomorphism of two components is certified by a bijection of their
vertex sets.  Lemma~\ref{l:equivalence-counting} gives
\. $\zeta \in\#\cdot\coNP.$
Note also \ts $\zeta\in\FP^\GI$.  Indeed, compare the at most $|V|$ components pairwise.
In particular, if \ts {\sc GraphIsomorphism} \ts is in~$\P$, then \ts
$\zeta\in\FP$.
\smallskip

\subsection{Nonisomorphic induced connected subgraphs}\label{ss:ex-nonisom}
Denote by $\ga(G)$ the number of nonisomorphic induced connected subgraphs of~$G$.
Trivially, $\ga(G)\le2^{|V|}$.  Consider nonempty subsets $S\subseteq V$
for which $G|_S$ is connected, with $S$ and $S'$ equivalent when
$G|_S\simeq G|_{S'}$.  Membership is in~$\P$ and equivalence is in~$\NP$,
so Lemma~\ref{l:equivalence-counting} gives
$\ga\in\#\cdot\coNP$.

{\small
\begin{rem}
Note that even if {\sc GraphIsomorphism} is in~$\P$, this argument still
gives only a $\#\cdot\coNP$ bound, since deciding whether there exists a
lexicographically smaller subset inducing an isomorphic graph is still an
existential search over exponentially many subsets.  On the other hand,
trees admit a polynomial-time
canonical form, and whether one tree occurs as a subtree of another can
be decided in polynomial time.  Counting canonical encodings of trees that
occur as subtrees of a given tree therefore gives a $\SP$ interpretation of the number
of its nonisomorphic connected subtrees.  Curiously, Goldberg and Jerrum \cite{GJ00}
proved that this function is $\SP$-complete under polynomial-time Turing reductions.
For bounds using $\CAN$, see Remark~\ref{r:subgraph-canonization}.
\end{rem}
}

\smallskip

\subsection{Induced Hamiltonian subgraphs}\label{ss:ex-Ham}
Denote by $\rho(G)$ the number of induced Hamiltonian subgraphs of \ts
$G=(V,E)$.
Trivially, \ts $\rho(G)\le 2^{|V|}$ \ts and
$$\rho(G) \ = \ \#\big\{S\subseteq V \, : \, \exists C \subseteq E(S),
\, C\in \text{\rm HamCycle}(G|_S) \big\},
$$
where %
\ts $\text{\rm HamCycle}(G|_S)$ \ts
consists of the edge sets of its Hamiltonian cycles.
Thus, by~\eqref{eq:NP-counting},
\[
\rho\. \in  \. \#\cdot\NP\. \subseteq\.\#\cdot\coNP.
\]
The following result shows that \ts $\rho$ \ts is unlikely to be
in~$\ts\SP$, or even in~$\ts\GapP$.

\begin{thm}\label{t:induced-subgraphs-HC}
We have:
\[
  \rho\in\GapP
  \quad\Longleftrightarrow\quad
  \NP\subseteq\SPP.
\]
In particular, \ts $\rho\notin\SP$ \ts unless
\ts $\NP\subseteq\SPP$.
\end{thm}

\begin{proof}
For \. ``$\Leftarrow$'',
let \ts $h: G \to \{0,1\}$ \ts be the characteristic function
of {\sc HamiltonianCycle}.  If \ts $\NP\subseteq\SPP$,
then \ts $h\in\GapP$.
Since
\[
  \rho(G) \ = \ \sum_{S\subseteq V} \. h(G|_S)\ts,
\]
we have $\rho\in \GapP$.

For \. ``$\Rightarrow$'',
suppose $\rho\in\GapP$. By inclusion--exclusion, we have
\[
  h(G) \ = \ \sum_{T\subseteq V}
        \. (-1)^{|V|\ts-\ts |T|}\. \rho(G|_T)\ts.
\]
Indeed, each subset $S$ that induces a Hamiltonian graph contributes
once for each $T\supseteq S$, with the indicated sign. Its contributions
sum to zero unless $S=V$, in which case the contribution is one.

Clearly, the signed sum is in $\GapP$, which implies that
 {\sc HamiltonianCycle} belongs to $\SPP$ by~\eqref{eq:SPP}. Since this problem is
$\NP$-complete and $\SPP$ is closed under
polynomial-time many-one reductions \cite[Cor.~5.8]{FFK94}, we have
$\NP\subseteq\SPP$.
\end{proof}

{\small

\begin{rem}\label{r:ham-variants}
The question in \cite[Open Problem~5.1]{Pak-OPAC} concerns Hamiltonian
spanning subgraphs $(V,E')$, with $E'\subseteq E$, rather than the induced
subgraphs counted here.  Both formulations count subgraphs admitting a
Hamiltonian cycle, whereas counting the cycles themselves is a classical
$\SP$-complete problem~\cite{Val79b}.
When $k$ is part of the input, the prescribed-size function
$$
(G,k)\ \longmapsto\ \#\{S\subseteq V:\ |S|=k,\ G|_S\text{ is Hamiltonian}\}
$$
is \. $(\#\cdot\NP)$-complete under parsimonious reductions, see~\cite[$\S$6]{KST89}.
\end{rem}}

\smallskip

\subsection{Many Hamiltonian cycles}\label{ss:ex-Ham-many}
Denote by $\rho_k(G)$ the number of induced subgraphs of~$G$ with at least $k$
Hamiltonian cycles, where $k\ge1$ is given in binary as part of the input.
Thus $\rho_1=\rho$, and~\eqref{eq:PP-comparisons} gives
$$\rho_k(G) \ = \ \#\big\{S\subseteq V \, : \, |\text{\rm HamCycle}(G|_S)|\ge k \big\}
\, \in \, \#\cdot\PP.
$$

{\small
\begin{rem}
If $k$ is fixed or given in unary, a list of $k$ distinct Hamiltonian cycles
is a polynomial-size certificate.  In this case the corresponding count
belongs to~$\#\cdot\NP$.
\end{rem}
}
\smallskip

\subsection{Nonisomorphic induced Hamiltonian subgraphs}\label{ss:ex-nonisom-Ham}
Denote by $\xi(G)$ the number of nonisomorphic induced Hamiltonian
subgraphs of~$G$.  Each isomorphism type is counted once, over all
subgraph sizes.  Hamiltonicity and isomorphism of induced subgraphs
are in~$\NP$, so Lemma~\ref{l:equivalence-counting} gives
$\xi\in\#\cdot\coNP$.  The lemma's least-certificate condition removes the
multiplicity of Hamiltonian cycles.  As before, having
{\sc GraphIsomorphism} $\in\P$ does not seem to help.

\begin{thm}\label{t:nonisom-Ham}
If $\xi\in\SP$, then $\NP=\UP$.
\end{thm}

\begin{proof}
Let $C_k$ be the cycle graph on~$k$ vertices, and let $S(G)$ be
obtained by subdividing every edge of~$G$ once.  Its induced
Hamiltonian subgraphs are exactly the subdivisions of cycles
of~$G$.  Indeed, every edge is incident with a subdivision vertex of degree
at most two, so a Hamiltonian cycle must use every edge of the
induced subgraph.  Conversely, subdividing a $k$-cycle gives an
induced~$C_{2k}$, since subdivision vertices of any chords are
omitted.  Compare the subdivision argument
in~\cite[$\S$2.4, Cor.~3]{Far86}.

Let $G$ be a connected graph on $n$ vertices, and assume that $n\ge4$.
For each \. $3\le k\le n-1$, add a disjoint~$C_{2k}$ to~$S(G)$ and join it
by one edge to a distinct subdivision vertex.  There are at least
$n-1$ such vertices, so this is possible.  The resulting graph
$X(G)$ is connected and has $O(n^2)$ vertices and edges.
Each edge connecting an added cycle to~$S(G)$ is a \defn{bridge},
since deleting it disconnects~$X(G)$.  Thus no cycle uses such an edge.
The added cycles supply the types \ts $C_6,C_8,\ldots,C_{2n-2}$.
The only additional possible type is~$C_{2n}$, which occurs
precisely when~$G$ is Hamiltonian.  Thus
\begin{equation}\label{eq:Ham-type-count}
\xi(X(G))\ =\
\begin{cases}
n-2,&\text{\ if \. $G$ \. is Hamiltonian},\\
n-3,&\text{\ otherwise}.
\end{cases}
\end{equation}

Suppose $\xi\in\SP$.  On input~$G$, construct~$X(G)$ and guess
$n-2$ distinct fixed-length witnesses, in lexicographic order, for
a polynomial-time predicate whose number of witnesses is
$\xi(X(G))$.  Each list has polynomial length and is guessed once.
The number of accepting computations is $1$ if $G$ is Hamiltonian,
and $0$ otherwise.

Finally, note that disconnected graphs have no Hamiltonian cycles,
and graphs with fewer than four vertices can be handled directly.
Hence {\sc HamiltonianCycle} is in~$\UP$.
Its $\NP$-completeness~\cite{GJT76} gives $\NP=\UP$.
\end{proof}

{\small
\begin{rem}\label{r:Ham-type-restrictions}
The same conclusion holds for connected planar bipartite graphs
of maximum degree at most three.  Apply the construction above to
connected planar cubic graphs, for which {\sc HamiltonianCycle} is
$\NP$-complete~\cite{GJT76}; the resulting graphs have all three properties.
\end{rem}

\begin{rem}\label{r:subgraph-canonization}
For the functions in $\S$\ref{ss:ex-nonisom} and
$\S$\ref{ss:ex-nonisom-Ham}, canonization gives
$$
\ga,\xi\ \in\ \#\cdot\NP^{\CAN}.
$$
For $\ga(G)$, count graphs~$K$ on~$[k]$, where $1\le k\le n =|V|$,
such that $K$ is connected, $\operatorname{Can}(K)=K$, and $K$ admits
an induced embedding into~$G$.  Here an induced embedding is an
injective vertex map preserving both adjacency and nonadjacency.
For $\xi(G)$, require in addition that~$K$ be Hamiltonian.
The embedding and a Hamiltonian cycle are existential certificates
for the $\NP^{\CAN}$ predicate. %
Each isomorphism class therefore contributes exactly one canonical graph.

These bounds do not assert membership in~$\SP^{\CAN}$, however.
In fact, for the fixed quasipolynomial-time $\CAN$ function, we have:
$$
\ga\in\FP^{\CAN}\ \text{ or }\ \xi\in\FP^{\CAN}
\quad\Longrightarrow\quad \NP\subseteq\QP.
$$
Indeed, for~$\ga$, use the $\SP$-hardness on trees from~\cite{GJ00}, and 
for~$\xi$, use~\eqref{eq:Ham-type-count}.  
Either assumption would give a quasipolynomial-time algorithm for an
$\NP$-complete problem by simulating the $\CAN$ queries.
\end{rem}

}
\smallskip

\subsection{Edge subsets destroying Hamiltonian cycles}\label{ss:ex-Ham-destroy}
Let $G=(V,E)$ be a simple graph.
For integers $0\le b\le r\le |E|$, denote by $\eta(G,r,b)$ the number
of edge sets $A\subseteq E$ of size~$r$ containing a set of at most
$b$ edges whose deletion from~$G$ destroys all Hamiltonian cycles:
$$
\eta(G,r,b)\ =\ \#\big\{A\subseteq E \ :\ |A|=r,\ \exists D\subseteq A,
\ |D|\le b,\ (V,E\sm D)~\text{\. is not Hamiltonian}\big\}.
$$
For a fixed~$A$, the condition in braces is in~$\Sigma_2$: guess~$D$ and
require that every $n$-edge subset of $E\setminus D$ fails to be a
Hamiltonian cycle, where $n=|V|$.  Thus
$$
\eta\ \in\ \#\cdot\Sigma_2\ts.
$$
When $r=|E|$, testing positivity of~$\eta(G,r,b)$ is exactly the minimum-cardinality
interdiction problem for undirected Hamiltonian cycles.  Gr\"une and Wulf
\cite[Thm~5]{GW26} prove that this decision problem is $\Sigma_2$-complete.

\medskip

\section{Group presentations}\label{s:present}

In this background section, we review several group
presentations and classical results in computational group theory.
These will be used in the next several sections for counting orbits,
subgroups, conjugacy classes, etc.

\subsection{General setup}\label{ss:groups-setup}
Unless stated otherwise, groups~$G$ are finite and given by a generating set
\ts $S=\{s_1,\ldots,s_\ell\}$; write \ts $G=\<S\>$.
We allow redundant generators, and all complexity bounds include~$\ell$.
A finite group $G$ has
a \defn{unique encoding}  if each group element is represented
by exactly one bit string.  The \defn{group membership problem} is the
decision problem \ts $[g\in^?G]$ \ts
of determining whether a given string encodes an
element of~$G$.

Every subgroup $H\le G$ has a generating tuple of at most
$\lfloor\log_2|G|\rfloor$ elements: starting with the trivial subgroup,
adjoining an element outside the subgroup already generated at least
doubles its order.  We use this existence bound for guessed tuples,
without requiring any reduction of the input generating set.

\subsection{Permutation and matrix groups}\label{ss:groups-perm}
A \defn{permutation group} \. $G\subseteq S_n$ \. is defined by a generating
set \ts $S=\{s_1,\ldots,s_\ell\}$.
A %
\emph{matrix group} \. $G \subseteq \GL(n,q)$ \. is a group
defined by a generating set \ts $S=\{s_1,\ldots,s_\ell\}\subseteq \GL(n,q)$,
with the finite field given explicitly.  We encode permutations by their
lists of images and matrices by their entries in a fixed representation
of the field.  Both therefore have unique encodings of their elements.
We speak of poly-time algorithms when their running time is polynomial
in $n$ and $\ell$, and also in $\log q$ for matrix groups.
\smallskip

\subsection{Black box groups}\label{ss:groups-mat-setup}
A \defn{black box group} \ts is a generalization of the notions of
permutation and matrix groups.  Suppose elements of $G$ are represented
by strings in \ts $U=\{0,1\}^N$ \ts and $G$ is given by a nonempty
generating set
\ts $S=\{s_1,\ldots,s_\ell\}$ \ts of valid encodings, with black box
multiplication, inversion and \defn{identity testing} \ts $[g=^?1]$ \ts
at cost~$\nu$.

In contrast with permutation and matrix groups, encodings in black
box groups need not be unique, and some strings in $U$
may be invalid.  Encodings are unique if distinct valid strings
represent distinct group elements.
Group operations are only required to be correct on
valid encodings.  Equality of two represented elements is tested by
\ts $[gh^{-1}=^?1]$.

Note that \ts $\log_2 |G|\le N$.
We speak of poly-time algorithms when their running time is polynomial
in $N$, $\ell$ and~$\nu$.
All complexity classes in the black-box setting are understood relative to the black-box group operations.
Clearly, for matrix groups both $N$ and $\nu$ \ts are \ts poly$(n,\log q)$.

\smallskip

\subsection{Permutation group management}\label{ss:groups-perm-manage}
For permutation groups, elements $g\in G$ can have superpolynomial word
length in~$S$, so word enumeration alone does not give an efficient
{group membership test} \ts $[g\in^?G]$.  In fact, the membership test and many other natural computations
can be performed in polynomial time:

\smallskip

\begin{lemma}[{\rm see e.g.\ \cite{FHL80,Ser03}}{}]\label{l:Sims}
For a permutation group $G\subseteq S_n$ given by a generating set $S=\{s_1,\ldots,s_\ell\}$,
there is a deterministic \ts {\rm poly}$(n,\ell)$ \ts time algorithm
to construct a generating set \ts $\<R\>=G$,
of size \ts $|R| \le \binom{n}{2}$, and such that all elements $g\in G$
have length $\le n$ in~$R$.

Furthermore, there are deterministic algorithms, polynomial in the
total input length, for the following tasks, with all subgroups given
by generating sets:

\smallskip
\nin {\small $(i)$} \ts compute \ts $|G|$,

\nin {\small $(ii)$} \ts decide group membership \ts $[\si \in^? G]$, for every \ts $\si \in S_n\ts$,

\nin {\small $(iii)$} \ts decide inclusion and equality of permutation
groups given by generators, and decide whether $H\le G$ is normal in~$G$,

\nin {\small $(iv)$} \ts compute generators for the normal closure
of $H\le G$, the smallest normal subgroup of~$G$ containing~$H$,

\nin {\small $(v)$} \ts compute generators for
$[H,K]=\<h^{-1}k^{-1}hk:h\in H,\ k\in K\>$, where $H,K\le G$
are given by generators.
\end{lemma}

\smallskip

The generating set constructed in the lemma is called a
\defn{strong generating set} (SGS).  The details of the construction
and its precise time complexity are not needed in this
paper.
For part~{\small $(iii)$}, inclusion and equality are tested on generators.
Normality is tested by checking that conjugation by each generator
of~$G$ and its inverse preserves~$H$.

For part~{\small $(iv)$}, repeatedly adjoin a conjugate of a current
generator by a generator of~$G$ or its inverse, whenever it lies outside
the subgroup already generated.  Stop when no such conjugate exists.
Membership testing detects each enlargement, and the length of the
subgroup chain is at most \. $\log_2|G|$.
For part~{\small $(v)$}, take the normal closure in~$\<H,K\>$
of the commutators of generators of~$H$ and~$K$.
Note that an SGS construction can depend on the input generating set~$S$.

Nilpotence and solvability are also decidable in polynomial time.
Compute the lower central or derived series using part~{\small $(v)$},
and stop when two successive terms agree.  Each series has at most
$\lfloor\log_2|G|\rfloor$ strict decreases, and the required property
holds exactly when the final term is trivial.

\subsection{Black box group management} \label{ss:black-box-manage}

\smallskip
For black box groups, short certificates replace the deterministic
membership tests used for permutation groups.
A \defn{straight-line program} from a generating tuple~$S$
starts with the identity and the elements of~$S$, and successively forms
products or inverses of previously obtained elements.  Its length is the
number of these group operations.  An identity encoding is obtained
from \ts $s_1s_1^{-1}\ts$.

\smallskip

\begin{lemma}[{\rm Babai--Szemer\'edi \cite{BS84}}]\label{l:Babai}
For a black box group $G$ represented by strings in \ts $U=\{0,1\}^N$, and
given by a generating set $S=\{s_1,\ldots,s_\ell\}$, every element \ts $g\in G$ \ts
is represented by the output of a straight-line program from~$S$ of length
$O(N^2)$.
\end{lemma}

\smallskip

Fix a polynomial bound supplied by the lemma.  A program of this bounded
length has a polynomial-length encoding and can be evaluated in polynomial
time.  In the black box setting, we use such programs as candidate
encodings of elements, and tuples of programs as candidate encodings of
tuples.  All their values are valid group elements.  The equivalence
relations below are tested on these values, so different programs for
the same element or tuple are identified.  Every element is represented,
and Lemma~\ref{l:equivalence-counting} counts one representative per
equivalence class, independently of these repetitions.

\smallskip

\begin{lemma}[{\rm Babai \cite{BS84,Bab92}}]\label{l:bb-management}
Let $G=\<S\>$ be a black box group, let $H,H'\le G$ be given by
generating sets, and let $g\in G$ be given by a valid encoding.
The following decision problems are in~$\NP$:
\smallskip

\nin {\small $(i)$} \ts group membership \ts $\big[g\in^?H\big]$,

\nin {\small $(ii)$} \ts subgroup inclusion \ts $\big[H\subseteq^?H'\big]$
and equality \ts $\big[H=^?H'\big]$.

\smallskip

Moreover, when the encodings are unique, we have:
\smallskip

\nin {\small $(iii)$} \ts group nonmembership \ts $\big[g\notin^?H\big]$
is in~$\AM$,

\nin {\small $(iv)$} \ts exact order \ts $\big[|H|=^?a\big]$ \ts
and index verification \ts $\big[[G:H]=^?v\big]$ \ts are in~$\AM\cap\coAM$,

\nin {\small $(v)$} \ts checking whether prescribed images
$s_i\mapsto t_i\in G$ define an automorphism of~$G$
is in $\ts\AM\cap\coAM$.  Here $a,v$ are positive integers given in binary.
\end{lemma}

For completeness, we give a quick outline of the proof, except for part~{\small $(iii)$}.

\begin{proof}
Part~{\small $(i)$} follows from Lemma~\ref{l:Babai}:
give a bounded straight-line program in the generators of~$H$
and compare its value with~$g$.
For part~{\small $(ii)$}, certify membership of the generators
in the appropriate subgroup.
Part~{\small $(iii)$} and the $\AM$ bound for exact order verification
are proved in~\cite{Bab92}.

For part~{\small $(iv)$},
to verify that a proposed order is wrong, guess a different order,
of at most $N+1$ bits, and verify it by the $\AM$ protocol.
For the index condition, guess the actual orders $b=|H|$ and $c=|G|$,
verify both, and check $c=vb$ or $c\ne vb$, respectively.

For part~{\small $(v)$}, let \ts $T:=(t_1,\ldots,t_\ell)$ \ts and let
$$
L_T\ : = \ \<(s_1,t_1),\ldots,(s_\ell,t_\ell)\> \ \subseteq \ G\times G\ts.
$$
Note that projection onto the first coordinate is surjective.
Thus the proposed images define an automorphism exactly when
$$
|L_T| \, = \, |G|\, = \, \big|\<T\>\big|\ts.
$$
Now guess and verify the three actual orders, and check these equalities
or their negation.  Here we use the closure of $\AM$ under
conjunction and existential quantification, see~\eqref{eq:AM-closure}
and $\S$\ref{ss:standard-classes}.
\end{proof}

{\small
\begin{rem}\label{r:group-properties}
For black box groups, testing whether $G$ is abelian is in~$\P$.
Curiously, solvability and nilpotence are in \. $\NP\cap\coRP$
(hence in~$\NP\cap\coNP$), without assuming unique encodings.
Positive certificates are given in~\cite[Cor.~5.18]{BS84}.
The $\coRP$ bound follows from the randomized constructions
of the derived and lower central series, see \cite[Cor.~1.6]{BCFLS95}
and \cite[Prop.~2.9]{CF92}.
The computed subgroups are always contained in the true terms,
and coincide with them at every step with high probability.
Testing triviality after~$N$ steps therefore always accepts positive
instances and rejects negative instances with probability at least~$1/2$.
\end{rem}
}
\medskip

\section{Orbits}\label{s:groups}

\subsection{Permutation and matrix groups} \label{ss:ex-orbits}
Under the hypotheses of Theorem~\ref{t:orbits-perm} below, both
$|G|$ and $|X/G|\cdot|G|$ are in~$\SP$, by counting group elements
and fixed pairs in Burnside's formula~\eqref{eq:intro-Burn}.
Lemma~\ref{p:half} then gives $|X/G|\in\#\cdot\PP$.
The following result places the number of orbits in Toda's counting hierarchy.

\smallskip

\begin{thm} \label{t:orbits-perm}
Let \ts $G=\<s_1,\ldots,s_\ell\>$ \ts be a finite group acting on
\ts $X\subseteq\{0,1\}^N$.  Assume unique polynomial-length encodings
of group elements, polynomial-time membership tests for~$G$ and~$X$,
and a circuit computing the action $(g,x)\mapsto g\cdot x$.
Then \.
$|X/G|\in\#\cdot\coNP$.
In particular, this holds for permutation groups $G\subseteq S_n$
given by generators, provided membership in~$X$ and the action can be
computed in polynomial time.
For the coordinate action of $G\subseteq S_N$ on
$X\subseteq\{0,1\}^N$, we have additionally
$|X/G|\in\SP^{\CAN}$.
\end{thm}

\begin{proof}
Orbit equivalence has an $\NP$ certificate consisting of $g\in G$
with $y=g\cdot x$.  Lemma~\ref{l:equivalence-counting} therefore counts
one lex-smallest element per orbit:
$$
|X/G| \ = \ \#\{x\in X:\ \forall g\in G,\quad
x\leqslant_{\text{lex}}g\cdot x\}.
$$
For permutation groups, the membership test for~$G$ is polynomial-time
by part~{\small $(ii)$} of Lemma~\ref{l:Sims}.
For the coordinate action, guess~$x$, check $x\in X$, and accept exactly
when $x=\operatorname{Can}_G(x)$, using one $\CAN$ query.
Since~$X$ is $G$-invariant, every canonical representative remains in~$X$.
Thus each orbit contributes exactly one accepting path.
\end{proof}

\smallskip

{\small
\begin{rem}\label{r:orbits-graph-examples}
The $\#\cdot\coNP$ conclusion of Theorem~\ref{t:orbits-perm}
remains valid when membership in~$X$ is in~$\NP$, by
Lemma~\ref{l:equivalence-counting}.
For coordinate actions, the test for a canonical representative then gives
the bound $\#\cdot\NP^{\CAN}$.
This gives another interpretation of the examples in
$\S$\ref{ss:ex-nonisom} and $\S$\ref{ss:ex-nonisom-Ham}.
Indeed, let $\Ga$ be a graph on $n$ vertices, and let $X$ consist of all labeled
copies, on subsets of~$\{1,\ldots,n\}$, of its nonempty connected
induced subgraphs.  The group $S_n$ acts on~$X$ by relabeling, with
$\ga(\Ga)$ orbits.  After checking that the graph is nonempty and connected,
membership in~$X$ is certified by an injective vertex map into~$\Ga$
preserving adjacency and nonadjacency.
Restricting to Hamiltonian induced subgraphs gives~$\xi(\Ga)$, 
since one can include a Hamiltonian cycle in the membership certificate.
\end{rem}}

\smallskip
\subsection{Black box groups}\label{ss:orbits-bb}

The following result is the black box analogue of
Theorem~\ref{t:orbits-perm}.

\smallskip

\begin{thm}\label{t:orbits-bb}
Let $G=\<s_1,\ldots,s_\ell\>$ be a black box group acting on
$X\subseteq\{0,1\}^m$.  Assume that membership in~$X$ and the action
$(g,x)\mapsto g\cdot x$ can be computed in polynomial time.
The encodings of elements of~$G$ need not be unique, but the action
must depend only on the represented group element.
Then the number of orbits satisfies \. $|X/G|\in\#\cdot\coNP$.
\end{thm}

\begin{proof}
Orbit equivalence has an $\NP$ certificate: give a bounded straight-line
program from the input
generators, evaluate it to obtain~$g$, and check that $y=g\cdot x$.
The Babai--Szemer\'edi Lemma~\ref{l:Babai} guarantees such a program for
every group element.  Lemma~\ref{l:equivalence-counting} now applies.
\end{proof}

{\small
\begin{rem}\label{r:orbits-bb}
Here too, membership in~$X$ need only be in~$\NP$, so the
relabeling examples in Remark~\ref{r:orbits-graph-examples} also fit
this formulation.
More generally, the $\#\cdot\coNP$ conclusion of
Theorem~\ref{t:orbits-perm} holds with $\NP$ membership in~$G$,
and group-element encodings need not be unique, provided the action
depends only on the represented element.
Elements of~$X$ retain their unique encodings.
Unique encodings of~$G$, together with the polynomial-time tests in
Theorem~\ref{t:orbits-perm}, place $|G|$ and $|X/G|\cdot|G|$ in~$\SP$
via~\eqref{eq:intro-Burn}.
\end{rem}
}

\smallskip

\subsection{Succinctly given actions}\label{ss:orbits-succinct}
We now allow generators to be specified by Boolean circuits computing
their action on binary strings.  Polynomial-length encodings of all
group elements are not assumed.

Let $\varphi$ be a Boolean formula in $n\ge1$ variables, let $N=2^n$,
and identify truth assignments with elements of $\zz/N\zz$.
On $X_n:=\{0,1\}\times\zz/N\zz$, let
$$
\tau(b,a)\. := \. (b,a+1),
\qquad
\sigma_\varphi(b,a) \. := \. (b\oplus\varphi(a),a),
$$
where the second coordinate is taken modulo~$N$, and \ts ``$\oplus$'' \ts denotes
addition modulo~$2$.  Circuits for these permutations and their inverses
are constructible in polynomial time: \. $\tau^{-1}$ subtracts~$1$, and
\ts $\sigma_\varphi^{-1}=\sigma_\varphi$.
Finally, let \ts $G_\varphi:\ts = \ts \<\tau,\sigma_\varphi\>$ \ts and
\ts $f(\varphi)\ts := \ts |X_n/G_\varphi|$.

\smallskip

\begin{thm}\label{t:succinct-orbits}
We have
$$
f(\varphi)\ =\
\begin{cases}
1,&\text{if $\varphi$ is satisfiable},\\
2,&\text{if $\varphi$ is unsatisfiable}.
\end{cases}
$$
Moreover, $f\in\#\cdot\coNP$, and
$$
f\in\SP\quad\Longleftrightarrow\quad\NP=\coNP=\UP.
$$
In particular, $f\in\SP$ implies $\PH=\NP$.
\end{thm}

\begin{proof}
The two $\tau$-orbits are $\{0\}\times\zz/N\zz$ and
$\{1\}\times\zz/N\zz$.  If $\varphi$ is unsatisfiable, then
$\sigma_\varphi$ is the identity.  Otherwise it interchanges
$(0,a)$ and $(1,a)$ for a satisfying assignment~$a$, joining the two
orbits.  This proves the formula and gives $f\in\#\cdot\coNP$:
count a bit~$c$, allowing $c=0$ always and $c=1$ only when
$\varphi$ is unsatisfiable.

If $f\in\SP$, let $M$ be a nondeterministic polynomial-time machine
with exactly $f(\varphi)$ accepting computations.  Guess two distinct
accepting computations $u<v$
in lexicographic order and verify both.  This gives
$\binom{f(\varphi)}{2}$ accepting computations, hence an unambiguous
algorithm for Boolean unsatisfiability.  Its $\coNP$-completeness gives
$\coNP\subseteq\UP\subseteq\NP$, so $\NP=\coNP=\UP$.
The converse follows from~\eqref{eq:counting-collapse}.
\end{proof}

{\small
\begin{rem}\label{r:succinct-encoding}
The input model is essential.  In the permutation group case of
Theorem~\ref{t:orbits-perm}, every element of $G\subseteq S_m$ has
an $O(m\log m)$-bit encoding, even when~$X$ is exponentially large.
Here, take $\varphi:=\neg x_1\wedge\cdots\wedge\neg x_n$.
The conjugates of $\sigma_\varphi$ by powers of~$\tau$ independently
interchange the two points above each of the $N$ positions.  These
generate a normal subgroup of order~$2^N$, and $\tau$ cyclically
permutes the positions, so
$$
|G_\varphi|\ =\ 2^N N\ =\ 2^{2^n+n}.
$$
An injective fixed-length encoding therefore requires at least
$2^n+n$ bits per group element.  Thus this construction lies outside
the input model of Theorem~\ref{t:orbits-perm} and does not establish
the same conditional separation there.
\end{rem}

\begin{rem}\label{r:nonextendable}
For a graph~$\Ga$ and $U\subseteq V(\Ga)$, let $b(\Ga,U)$ count
the $S_3$-orbits of proper partial $3$-colorings on~$U$ which do not
extend to~$\Ga$, with $S_3$ permuting colors; see~\cite{Kra93}.
Here the group is fixed and explicit, while a $\coNP$ condition
defines the set on which it acts.  Checking the least of the six color permutations
gives membership in~$\#\cdot\coNP$.
For hardness, apply the standard $3$-coloring gadgets~\cite{GJS76}
to the problem of counting assignments~$x$ satisfying $\forall y\,\psi(x,y)$,
which is $\#\cdot\coNP$-complete under parsimonious reductions~\cite[Prop.~2.2]{DHK05}.
Include in~$U$ the palette triangle and one vertex for each counted Boolean
variable, adjacent to the third palette vertex.
Fixing the palette gives one partial coloring per assignment; this
coloring extends exactly when $\exists y\,\neg\psi(x,y)$.
Thus the reduction is parsimonious, giving $\SNP$-completeness.  By
\eqref{eq:NP-counting} and~\eqref{eq:counting-collapse}, we have \ts
$b\in\SP$ \ts if and only if \ts $\NP=\coNP=\UP$.
\end{rem}
}

\medskip

\section{Conjugacy classes} \label{s:conj-classes}

\subsection{Permutation groups} \label{ss:perm-conj-classes}
For a finite group $G$, denote by $k(G)$ the number of
conjugacy classes of~$G$. By definition, $g,h\in G$ are in the same
conjugacy class if $g=a^{-1}ha$ for some $a\in G$.   Recall from the
Introduction the following
\emph{Frobenius formula} \ts for the number of conjugacy classes:
$$
k(G) \ = \ \frac{1}{|G|} \ \#\big\{\ts (g,h) \in G\times G \, : g \ts h \ts = \ts h \ts g \ts \big\}.
$$
Now Lemma~\ref{p:half} and part~{\small $(ii)$} of Lemma~\ref{l:Sims} imply that
\ts $k(G) \in \#\cdot\PP$ \ts for a permutation group.  The following
result gives an inclusion in Toda's hierarchy:

\smallskip

\begin{thm}\label{t:cc-perm}  Let \ts $G\subseteq S_n$ \ts be a permutation group
given by a generating set \ts $S=\{s_1,\ldots,s_\ell\}$,
and let $v$ be a positive integer given in binary.  Then \ts $k\in\#\cdot\coNP$.
Moreover, denote by \ts $k_v(G)$ \ts the number of conjugacy classes of~$G$
of size~$v$.  Then: \. $k_v\in\#\cdot\coNP$.
\end{thm}

\begin{proof}
The first assertion follows from Theorem~\ref{t:orbits-perm} applied
to the conjugation action of~$G$ on itself.
For the second part, consider pairs \ts $(g,T)$, where $g\in G$ and $T$ is a tuple of at most
$\lceil n\log_2 n\rceil$ elements of~$G$.  Identify $(g,T)$ and $(h,Z)$
if there exists $a\in G$ such that
\[
h=a^{-1}ga,\qquad \<Z\>=a^{-1}\<T\>a.
\]
Membership in this set of pairs is in~$\P$, and the equivalence relation
is in~$\NP$, by Lemma~\ref{l:Sims}.
Write $C_G(g)=\{x\in G:xg=gx\}$ for the centralizer of~$g$.
Retain only pairs satisfying
\[
\<T\>=C_G(g),\qquad v|\<T\>|=|G|,
\]
which are invariant conditions.
The inclusion $\<T\>\subseteq C_G(g)$ is checked on generators.
Failure of the reverse inclusion has a witness $x\in G$ with
$xg=gx$ and $x\notin\<T\>$, verifiable in polynomial time.
Group orders are also computable in polynomial time by part~{\small $(i)$}
of Lemma~\ref{l:Sims}.  Thus, the two
restrictions form a $\coNP$ predicate invariant under the equivalence
relation.  Since every centralizer has a bounded generating tuple and
the conjugacy class of~$g$ has size $[G:C_G(g)]$, the retained equivalence
classes are counted by~$k_v(G)$.
Now Lemma~\ref{l:equivalence-counting} and Remark~\ref{rem:predicate}
imply the result.
\end{proof}

\smallskip

\subsection{Bounds from canonization}
String canonization gives oracle bounds for~$k$ and~$k_v$ and places
both functions in~$\SP$ for solvable groups, see~$\S$\ref{ss:def-GI}.
\smallskip

\begin{thm}\label{t:cc-canonization}
Let \ts $G\subseteq S_n$ \ts be a permutation group
given by a generating set \ts $S=\{s_1,\ldots,s_\ell\}$,
and let $v$ be a positive integer given in binary.  Then
$$
k,k_v\ \in\ \SP^{\CAN}\ \subseteq\ \#\cdot\QP.
$$
Moreover, for solvable permutation groups, we have $k,k_v \in \SP$.
\end{thm}

\begin{proof}
An empty generating list gives $G=\{1\}$, so $k(G)=1$ and
$k_v(G)$ equals~$1$ for $v=1$ and~$0$ otherwise.
Assume now that $\ell\ge1$.
Encode $g\in G$ by its binary matrix~$A_g$, where
\[
 A_g(i,j)=1\quad\Longleftrightarrow\quad j=g(i).
\]
View~$A_g$ as a string on~$[n]^2$, ordered lexicographically.
Let~$\ts\wh G\simeq G$ \ts be the image of the faithful action
$h:(i,j)\mapsto(h(i),h(j))$ for~$h\in G$.
Its generators are constructed from those of~$G$ in polynomial time.
This action sends~$A_g$ to~$A_{hgh^{-1}}$, so the orbit of~$A_g$
consists exactly of the matrices encoding the conjugates of~$g$ in~$G$.

A counting machine guesses~$g$ in its unique image-list encoding,
rejects invalid encodings, tests $g\in G$ using Lemma~\ref{l:Sims},
and accepts exactly when
\[
 A_g=\operatorname{Can}_{\wh G}(A_g).
\]
This test uses one $\CAN$ query.  Prescribed zero padding gives
witnesses of a fixed polynomial length.
Since the canonical form lies in its input orbit and is constant on
that orbit, each conjugacy class gives exactly one accepting path.
This proves $k\in\SP^{\CAN}$.

For~$k_v$, we also compute the order of the centralizer
$C=C_G(g)$ using $\CAN$.
Let $G_0=G$, let $G_i$ be the subgroup fixing $1,\ldots,i$
pointwise, and put $C_i=C\cap G_i$, for $0\le i\le n$.
Schreier--Sims computes generators of the~$G_i$ in polynomial time;
it also computes the orbit of~$i$ under~$G_{i-1}$ and, for each
point~$j$ in this orbit, an element $t_j\in G_{i-1}$ with
$t_j(i)=j$, see~\cite{FHL80,Ser03}.
All elements of~$G_{i-1}$ taking~$i$ to~$j$ form the coset $t_jG_i$.
Thus some such element centralizes~$g$ if and only if
\[
\operatorname{Can}_{\wh G_i}(A_g)
 =
\operatorname{Can}_{\wh G_i}(A_{t_j^{-1}gt_j}),
\]
where $\wh G_i$ is the induced action of~$G_i$ on~$[n]^2$.
Let $d_i$ be the number of points~$j$ for which this equality holds.
It is the size of the orbit of~$i$ under~$C_{i-1}$, so
\[
|C_G(g)|=\prod_{i=1}^{n}[C_{i-1}:C_i]
         =\prod_{i=1}^{n}d_i,
\]
because $C_n=\{1\}$.
There are $O(n^2)$ comparisons, each involving strings of length~$n^2$.
After the test for a canonical representative above, retain~$g$ exactly when
$v|C_G(g)|=|G|$.  Group order is computable in polynomial time by
Lemma~\ref{l:Sims}, proving $k_v\in\SP^{\CAN}$.
The quasipolynomial bounds follow from~\eqref{eq:canonization-counting}.

If~$G$ is solvable, so are all the induced groups~$\wh G$ and~$\wh G_i$.
For these groups, use the polynomial-time string canonization
algorithm of Babai--Luks~\cite[Thm~3.5]{BL83} in the same constructions.
The resulting predicates are polynomial-time decidable, proving
membership in~$\SP$ for both counts.
Solvability is decidable in polynomial time, see
$\S$\ref{ss:groups-perm-manage}, so rejecting nonsolvable inputs gives
total~$\SP$ functions.
\end{proof}

\smallskip
\subsection{Computational hardness} \label{ss:perm-hard}
The following result gives a computational hardness counterpart
to Theorem~\ref{t:cc-canonization}.  It resolves the question in
\cite[$\S$13.5{}\ts{}(5)]{Pak-OPAC}.

\begin{thm}[{\rm \cite[Thm~1.2]{Pak26}}{}]\label{t:SP-perm}
For permutation groups given by generators, the function \ts
$k$ \ts is \ts $\SP$-hard under polynomial-time Turing reductions.
Hardness holds for $p$-groups of nilpotency class at most two and
exponent~$p$, for every fixed odd prime~$p$.
\end{thm}

\smallskip
Together with Theorem~\ref{t:cc-canonization}, this gives $\SP$-completeness
for~$k$ on nilpotent and solvable permutation groups.
See~$\S$\ref{ss:finrem-conj-classes} for further examples and discussion.

\smallskip

\subsection{Conjugacy classes in black box groups}\label{ss:black-box-sub}
We can now prove the following black box analogue of
Theorem~\ref{t:cc-perm}.

\smallskip

\begin{thm}\label{t:cc-bb}  Let $G$ be a black box group
defined by a generating set \ts $S=\{s_1,\ldots,s_\ell\}$.
Then $k(G)\in\#\cdot\coNP$.  If the encodings are unique and $v$ is
a positive integer given in binary, then
$$
k_v(G)\, \in \, \#\cdot\coAM\subseteq\#\cdot\Si_2\..
$$
\end{thm}

\begin{proof}
Use bounded straight-line programs from~$S$ as candidates.
Two programs are equivalent if their values are conjugate in~$G$.
This relation is in~$\NP$: guess a bounded program for a conjugator
and test the conjugacy equation on the evaluated elements.
Lemma~\ref{l:equivalence-counting} gives the bound for~$k(G)$.

Now assume that encodings are unique.  For $k_v(G)$, use the pairs
and equivalence relation from the proof of
Theorem~\ref{t:cc-perm}, now with tuples~$T$ of length at most~$N$.
Represent the entries by bounded programs from~$S$, as above.
Membership of pairs is in~$\P$, and equivalence is in~$\NP$ by
part~{\small $(ii)$} of Lemma~\ref{l:bb-management}.

The condition $\<T\>=C_G(g)$ is in~$\coAM$.  Check commutation with the
generators of~$\<T\>$. Note that failure of the reverse inclusion is witnessed by
an element $x\in G$ commuting with~$g$ but outside~$\<T\>$.
Represent $x$ by a bounded program from~$S$; the last test is in~$\AM$ by
part~{\small $(iii)$} of Lemma~\ref{l:bb-management}.

Part~{\small $(iv)$} of Lemma~\ref{l:bb-management} gives the index
condition in~$\coAM$.
Thus the following restrictions form an invariant $\coAM$ predicate:
\[
\<T\>=C_G(g),\qquad [G:\<T\>]=v.
\]
The selected equivalence classes are again counted by~$k_v(G)$,
so Lemma~\ref{l:equivalence-counting} and Remark~\ref{rem:predicate} apply.
\end{proof}

\medskip

\section{Maximal subgroups} \label{s:max}

\subsection{Maximal subgroups of permutation groups} \label{ss:perm-max-subgroups}
Denote by $\mu(G)$ the number of conjugacy classes of \emph{maximal subgroups}
of~$G$, and denote by $\mu_v(G)$ the number of conjugacy classes of maximal subgroups
of~$G$ of index~$v$.  These quantities arise naturally in connection
with random generation, see e.g.\ \cite{KL90}.  The following result follows the
previous pattern:

\smallskip

\begin{thm}\label{t:max-perm}  Let \ts $G\subseteq S_n$ \ts be a permutation group
given by a generating set \ts $S=\{s_1,\ldots,s_\ell\}$,
and let $v$ be a positive integer given in binary.
Then: \. $\mu(G),\ \mu_v(G)\in\#\cdot\coNP$.
\end{thm}

\begin{proof}
Consider tuples $T$ of at most \ts $k:=\lceil n\log_2 n\rceil$ \ts elements of~$G$,
including the empty tuple.  Two tuples are equivalent when the subgroups
they generate are conjugate in~$G$.  Membership of tuples is in~$\P$,
and equivalence is in~$\NP$, by Lemma~\ref{l:Sims}.
For $H=\<T\>$, maximality is the invariant $\coNP$ condition
\begin{equation}\label{eq:max}
H\ne G,\qquad
\forall x\in G,\quad \ \, x\in H\ \ \text{or}\ \  \<H,x\>=G.
\end{equation}
Lemma~\ref{l:equivalence-counting} and Remark~\ref{rem:predicate}
now give the bound for~$\mu$.
Every subgroup has a tuple of the stated length, and the equivalence
relation identifies all tuples generating conjugate subgroups.
For $\mu_v$, impose the additional polynomial-time condition
$v|H|=|G|$.
\end{proof}

\smallskip

\subsection{Maximal subgroups in black box groups}\label{ss:max-black-box}
As with conjugacy classes, we obtain a slightly weaker upper
bound for matrix and black box groups, for similar reasons.
We include the proof as it resolves somewhat different technical challenges.

\smallskip

\begin{thm}\label{t:max-bb}  Let $G$ be a black box group with unique
encodings, defined by a generating set \ts $S=\{s_1,\ldots,s_\ell\}$,
and let $v$ be a positive integer given in binary.
Then:
$$\mu(G)\., \ \mu_v(G) \ \in \ \#\cdot\coAM\subseteq\#\cdot\Sigma_2\,.$$
\end{thm}

\begin{proof}
Represent subgroups $H=\<T\>$ by tuples of at most~$N$ bounded programs from~$S$,
as in~$\S$\ref{ss:black-box-manage}, and identify conjugate subgroups.
Membership is in~$\P$ and equivalence is in~$\NP$ by
Lemma~\ref{l:bb-management}.  Properness, i.e.\ checking that \ts $H \ne G$,
is in~$\coNP$: since $H\subseteq G=\<S\>$, equality $H=G$ is equivalent
to every input generator $s\in S$ belonging to~$H$, an $\NP$ condition
by the same lemma.
For a proper subgroup, failure of maximality is
equivalent to
$$
\exists x\in G,\quad\exists s\in S,\qquad
x\notin H,\quad s\notin\<T,x\>.
$$
Represent $x$ by a bounded program from~$S$.  The two nonmembership tests are
in~$\AM$ by part~{\small $(iii)$} of Lemma~\ref{l:bb-management};
hence their existential conjunction is
in~$\AM$.  Maximality is therefore an invariant $\coAM$ condition.
Lemma~\ref{l:equivalence-counting} and Remark~\ref{rem:predicate} give
$\mu(G)\in\#\cdot\coAM$.
For $\mu_v$, add the invariant $\coAM$ index condition from
part~{\small $(iv)$} of Lemma~\ref{l:bb-management}.
\end{proof}

{\small

\begin{rem}\label{r:bb-order}{\rm
There is also a direct $\PH$ verification of maximality, even without
unique encodings.  As above, properness is in~$\ts\coNP$.  For each bounded
straight-line program from~$S$ with value~$x$, require a certificate
for \ts $x\in H$ \ts or \. $S\subseteq\<T,x\>$, using
parts {\small $(i)$} and {\small $(ii)$} of Lemma~\ref{l:bb-management}.
This is a $\Pi_2$ condition; invalid program codes are ignored.

Requiring the least tuple code in its conjugacy
class adds a $\coNP$ condition, so \. $\mu(G)\in\#\cdot\Pi_2$.
With unique encodings, exact order verification is in
$\AM\subseteq\Pi_2$ by part~{\small $(iv)$} of the same lemma,
giving $\mu_v(G)\in\#\cdot\Pi_2$ as well.
Theorem~\ref{t:max-bb} is stronger under that hypothesis,
see~\eqref{eq:Toda-chain}.

For randomized polynomial-time algorithms for matrix groups of odd
characteristic using factoring and discrete logarithm oracles,
see~\cite{BBS09}.  Such oracle calls are computable in~$\FP^\NP$,
so the relativized version of~\eqref{eq:BPP-PH} still gives a
polynomial-hierarchy bound.
}\end{rem}

\begin{rem}\label{r:bb-generators}{\rm
Short membership certificates can alternatively be obtained using a more
elegant construction of \emph{Erd\H{o}s--R\'enyi generators} of~\cite{Bab91}.
See also~\cite{Dix08} for a construction using symmetrized random subproducts.
While this was our original approach to showing that these counting functions
lie in Toda's counting hierarchy, it gives somewhat weaker upper bounds.
}\end{rem}
}

\medskip

\section{Further results on counting subgroups}\label{s:further}

Other subgroup counts can be easier.  We include their analysis for
completeness, and because they fit well with other results in this paper.

\subsection{Sylow subgroups}\label{ss:subgroups-Sylow}
For permutation groups, Sylow
subgroups have been extensively studied from the computational point of view,
see \cite{Kan85,Kan90}.  For a given prime~$p$, their number is in~$\FP$.
Indeed, if $P$ is a Sylow $p$-subgroup, then
$$
n_p(G)\ = \ |G|/|N_G(P)|\ts.
$$
Now, both $P$ and its normalizer $N_G(P)$ can be computed in polynomial
time by~\cite{Kan85,Kan90}.  Their orders can then be computed in
polynomial time by Lemma~\ref{l:Sims}, which proves the claim.

Note also that up to conjugation, the number of Sylow $p$-subgroups
is one for each fixed prime~$p$, since all Sylow $p$-subgroups are conjugate.
For background on Sylow subgroups, see e.g.~\cite{Isa08}.

\smallskip

\subsection{General subgroups of permutation groups}\label{ss:subgroups-gen}
The number of subgroups of a permutation group is in~$\SP$.
Here conjugate subgroups are counted separately.
Indeed, count one canonical generating sequence per subgroup, using the
\emph{Hulpke--Linton algorithm} \cite[Alg.~10]{HL03}:
for a guessed tuple~$T$, check that its entries belong
to~$G$ and that it equals the canonical sequence of~$\<T\>$.
The sequence has polynomial length and is computable in polynomial time.

Note that one may impose any polynomial-time subgroup property; see e.g.\
the extensive review in \cite{Ser03}.   Thus the numbers of normal, abelian, nilpotent
and solvable subgroups are in~$\SP$.  The same holds for the numbers
of $p$-subgroups and of subgroups of given order.

For the nilpotence and solvability tests, see~$\S$\ref{ss:groups-perm-manage}.

Finally, the numbers of conjugacy classes of these subgroups belong
to~$\#\cdot\coNP$ by Lemma~\ref{l:equivalence-counting}.
We omit the details.

\smallskip

\subsection{Computational hardness}\label{ss:subgroups-CS-hard}
In the other direction, it turns out that counting the number of
subgroups is $\SP$-complete, as the following AI-assisted theorem shows.
It is rather surprising that this basic result was not known
until now.

\smallskip

\begin{thm}[{\rm \cite{Pak26}}{}]\label{t:subgroup-counting}
For a permutation group~$G$ given by generators, the number of subgroups
of~$G$ is $\SP$-complete under polynomial-time Turing reductions.
Hardness holds even when~$G$ is a $p$-group of nilpotency class at most
two and exponent~$p$.  The prime~$p$ is allowed to vary.
\end{thm}

\smallskip

The second part also gives $\SP$-completeness for the numbers of
nilpotent and solvable subgroups.  For abelian subgroups, the same
result is proved in~\cite[Thm~1.1]{Pak26}.
The membership claims follow from the Hulpke--Linton algorithm.

\smallskip
\subsection{Black box groups}\label{ss:bb-subgroup-counts}
The numbers of solvable and nilpotent subgroups of a black box
group~$G$, counted either individually or up to conjugacy in~$G$,
belong to~$\#\cdot\coNP$.  Unique encodings are not required.
Indeed, represent each subgroup by a tuple of at most~$N$ bounded
straight-line programs from the input generators.
Restricting to tuples generating solvable or nilpotent subgroups
gives an~$\NP$ membership predicate by Remark~\ref{r:group-properties}.
Equality and conjugacy of the generated subgroups are in~$\NP$
by Lemma~\ref{l:bb-management}, so Lemma~\ref{l:equivalence-counting}
applies.

\medskip

\section{Homomorphisms and epimorphisms}\label{s:groups-hom}

Let $G=\<s_1,\ldots,s_\ell\>$ and $H$ be finite groups given by generators.
Write $\operatorname{Hom}(G,H)$ for the set of homomorphisms $G\to H$.
Each homomorphism is specified by the images of the generators \ts $s_1,\ldots,s_\ell\ts $.
The group $H$ acts on these maps by conjugating all their values.
Allowing infinite source groups, $\operatorname{Hom}(\zz,H)/H$ \ts is the set
of conjugacy classes of~$H$, while $\operatorname{Hom}(\zz^2,H)/H$ \ts
consists of commuting pairs of elements of~$H$, up to conjugation.

An \defn{embedding} is an injective homomorphism, and an
\defn{epimorphism} is a surjective homomorphism.
Also, write $\operatorname{Out}(G)=\operatorname{Aut}(G)/
\operatorname{Inn}(G)$ for the group of automorphisms modulo inner
automorphisms.  The following result further generalizes the first
part of Theorem~\ref{t:cc-perm}.

\smallskip

\begin{thm}\label{t:homomorphism-orbits}
For permutation groups and for black box groups, we have:
$$
|\operatorname{Hom}(G,H)/H|\,\in\,\#\cdot\coNP\ts.
$$
The same holds for embeddings and epimorphisms.
In particular, $|\operatorname{Out}(G)|\in\#\cdot\coNP$.
For permutation groups, all these functions are in~$\SP^{\CAN}\subseteq\#\cdot\QP$.
For permutation groups with solvable target, they are in~$\SP$.
\end{thm}

\begin{proof}
For a proposed image tuple
$T=(t_1,\ldots,t_\ell)\in H^\ell$, represent its entries in the black box
case by bounded straight-line programs from the generators of~$H$.
We have:
$$
L_T \ = \ \big\<(s_1,t_1),\ldots,(s_\ell,t_\ell)\big\> \ \subseteq \ G\times H.
$$
Projection onto $G$ is surjective.  Thus $T$ fails to define a
homomorphism exactly when $(1,h)\in L_T$ for some $h\ne1$.
By Lemma~\ref{l:Babai}, this has an $\NP$ certificate: a bounded program
in the generators of~$L_T$ whose value has first coordinate~$1$ and
second coordinate different from~$1$.

Among homomorphisms, failure of injectivity is similarly witnessed by
$(g,1)\in L_T$ with $g\ne1$.
Membership of image tuples is in~$\NP$, as is their simultaneous
conjugacy in~$H$.  The homomorphism condition, and the injectivity
condition when imposed, are invariant $\coNP$ predicates, so
Lemma~\ref{l:equivalence-counting} and Remark~\ref{rem:predicate} apply.

For epimorphisms, include in the membership predicate certificates
expressing every input generator of~$H$ in~$T$, as in
part~{\small $(ii)$} of Lemma~\ref{l:bb-management}.
Taking automorphisms $G\to G$ modulo conjugation of their values gives
the assertion for $\operatorname{Out}(G)$.

For the oracle bound, let $G\subseteq S_n$ and $H\subseteq S_m$.
The group $G\times H$ acts on the disjoint union of the two domains,
so Lemma~\ref{l:Sims} computes $|L_T|$ in polynomial time.
The tuple~$T$ defines a homomorphism exactly when $|L_T|=|G|$.
For such a tuple, injectivity is equivalent to $|\<T\>|=|G|$,
and surjectivity to $\<T\>=H$; both conditions are also decidable
in polynomial time.

Encode~$T$ by the string $a_T$ on $[\ell]\times[m]^2$ defined by
$a_T(i,u,v)=1$ exactly when $v=t_i(u)$.
Let $\wh H$ be the induced permutation group acting by
$h:(i,u,v)\mapsto(i,h(u),h(v))$.
Its generators are constructed in polynomial time, and its orbits
on these strings are exactly the simultaneous conjugacy classes
of the tuples~$T$.
Guess a uniquely encoded tuple~$T$, check $T\in H^\ell$ and the required
homomorphism conditions, and accept exactly when
$a_T=\operatorname{Can}_{\wh H}(a_T)$.
Each class contributes one accepting path.
Empty generating tuples are handled directly.
This proves all the $\SP^{\CAN}$ bounds.
If~$H$ is solvable, so is~$\wh H$.  Now the polynomial-time canonization
algorithm of~\cite[Thm~3.5]{BL83} gives the last part.
\end{proof}

{\small

\begin{rem}\label{r:group-sharpP}{\rm
For permutation groups, the numbers of homomorphisms, embeddings,
epimorphisms and automorphisms themselves are in~$\SP$.
Indeed, the polynomial-time tests in the proof of
Theorem~\ref{t:homomorphism-orbits} verify the uniquely encoded
image tuples without identifying conjugate tuples.

For black box groups with unique encodings, proposed automorphisms
can be verified in~$\AM\cap\coAM$ by
part~{\small $(v)$} of Lemma~\ref{l:bb-management}.
On the hardness side, \cite[Cor.~1.1.1]{SW26} implies that counting
homomorphisms to a fixed nonabelian nilpotent group is $\SP$-complete
via Turing reductions, even for nilpotent permutation-group sources.
}\end{rem}
}

\medskip

\section{Double cosets}\label{s:groups-double-cosets}

For subgroups $H,K\subseteq G$, denote by $H\backslash G/K$ the set
of \emph{double cosets} $HgK$, where $g\in G$.

\begin{prop}\label{p:double-cosets}
Let $G,H,K$ be given by generating sets, with $H,K\subseteq G$.
For permutation groups and for black box groups,
the number \ts of double cosets \ts$|H\backslash G/K|$ \ts is in \ts $\#\cdot\coNP$.
For permutation groups, it is also in~$\SP^{\CAN} \subseteq\#\cdot\QP$. 
\end{prop}

\begin{proof}
Use the element encodings from~$\S$\ref{ss:black-box-manage} in the black box case.
The equivalence relation
$$
g\.\sim \. g'\quad\Longleftrightarrow \ \ \quad
g'\. = \. h\ts g\ts k\quad \text{ for some } \ \ h\in H,\ \. k\in K
$$
is in~$\NP$: supply bounded programs for~$h,k$ in the generators
of~$H,K$ and test the equation.
Lemma~\ref{l:equivalence-counting} applies.

For the oracle bound, suppose $H,K\subseteq G\subseteq S_n$ and
encode~$g$ by the permutation matrix~$A_g$ used in the proof of
Theorem~\ref{t:cc-canonization}.
Let $L$ be the permutation group on~$[n]^2$ induced by
$(h,k):(i,j)\mapsto(k(i),h(j))$, for $(h,k)\in H\times K$.
Its generators are computable in polynomial time.
The action sends~$A_g$ to~$A_{hgk^{-1}}$, so its orbit consists
exactly of the matrices of the elements in~$HgK$.
Guess~$g$, verify $g\in G$, and accept exactly when
$A_g=\operatorname{Can}_{L}(A_g)$.
This gives one accepting path per double coset and proves the claim.
\end{proof}

{\small
\begin{rem}\label{r:double-coset-examples}{\rm
When $H=K$, the count is the \emph{rank} of the transitive coset
action on $\Om=G/H$, namely the number of orbits on $\Om\times\Om$:
$$
|H\backslash G/H|\,=\,
\#\bigl(G\backslash(\Om\times\Om)\bigr)
\ =\ \dim_{\cc}\operatorname{End}_{\cc G}(\cc[\Om]).
$$
For the last equality, the entries of a matrix commuting with the action are constant
on each orbit of pairs.  This is also the dimension of the Hecke algebra of
$H$-bi-invariant functions on $G$, see e.g.~\cite[p.~281]{CR81}.
The coset action is specified by $G,H$ and need not be written out.
}\end{rem}
}
\medskip

\section{Representations over finite fields}\label{s:groups-representations}

Here we use a different input model: a finite presentation
$$
\Ga \, = \, \<x_1,\ldots,x_r\mid w_1,\ldots,w_t\>
$$
is given explicitly, and $\Ga$ need not be finite.
Let $\fq$ be given explicitly, with uniquely encoded elements and
arithmetic computable in time polynomial in $\log q$, and let $d\ge1$ be given in unary.  A \defn{representation} is a homomorphism
\ts $\rho:\Ga\to\GL(d,\ff_q)$, specified by the matrices \ts
$A_i=\rho(x_i)$.  Two representations are \defn{equivalent} \ts if
their tuples satisfy \ts $B_i=C^{-1}A_iC$ \ts for all $i$, for some \ts
$C\in\GL(d,\ff_q)$.
A representation is \defn{irreducible} if the matrices $A_i$ have no
common invariant subspace $0\ne W\subsetneq\fq^d$.

\begin{thm}\label{t:finite-field-representations}
The number of representations $\Ga\to\GL(d,\ff_q)$ is in $\SP$.
The number of their equivalence classes, and the number of equivalence
classes of irreducible representations, are in $\#\cdot\coNP$.
\end{thm}

\begin{proof}
Guess the invertible matrices $A_1,\ldots,A_r$ and verify
$w_j(A_1,\ldots,A_r)=I$ for all $j$.  Each representation has
exactly one such tuple, and all tests take polynomial time.
Equivalence is in $\NP$, with the change of basis $C$ as a certificate.
Thus Lemma~\ref{l:equivalence-counting} applies.

Reducibility has an $\NP$ certificate: a basis of $W$, whose invariance is checked by linear
algebra.  Irreducibility is therefore an invariant $\coNP$ condition,
so the last assertion follows from Lemma~\ref{l:equivalence-counting}
and Remark~\ref{rem:predicate}.
\end{proof}

{\small
\begin{rem}\label{r:finite-field-representations}{\rm
Already for the fixed target $\GL(2,\ff_2)$, counting representations
of finitely presented groups is $\SP$-complete via Turing reductions,
by \cite[Thm~1]{SW26}.

The conclusions of Theorem~\ref{t:finite-field-representations}
also hold when the source is a permutation group given by generators.
Indeed, a presentation with polynomial-size straight-line-program
relators can be constructed in polynomial time, see
\cite[Thm~8.8]{Wuu18}, and these relators can be evaluated on matrices.
}\end{rem}
}

\medskip

\section{Nielsen equivalence}\label{s:nielsen}

\subsection{Definitions} \label{ss:nielsen-def}
Let \ts $F_r=\<x_1,\ldots,x_r\>$ \ts be the free group of rank~$r$, and let
$$
\GEN_r(G)=\big\{(g_1,\ldots,g_r)\in G^r:\
\<g_1,\ldots,g_r\>=G\big\}.
$$
The \defn{product replacement graph} \ts $\Ga_r(G)$ \ts has this vertex set,
with edges given by moves
$$
g_i\longmapsto g_i g_j^{\pm1}\quad\text{and}\quad
g_i\longmapsto g_j^{\pm1}g_i\quad \text{where} \quad i\ne j,
$$
leaving the other entries unchanged.  We retain loops and multiple edges.
We refer to \cite{Pak01} for an introduction and an overview.

On~$F_r$, these moves form the standard generating set~$S_r$ of
$\operatorname{SAut}(F_r)$, the index-two subgroup of
$\operatorname{Aut}(F_r)$ inducing determinant one on
$F_r/[F_r,F_r]\simeq\zz^r$, see \cite[Prop.~1.2]{LP01}.
Adding coordinate interchanges and inversions gives the full
\defn{Nielsen equivalence} relation.  Under the identification of generating
tuples with surjective homomorphisms $F_r\to G$, its classes are the
$\operatorname{Aut}(F_r)$-orbits under precomposition.

Denote their number by \ts $\nu_r(G)$.  Each class is a union
of one or two components of~$\ts \Ga_r(G)$.  Similarly, denote by
\ts $\nu^\ast_r(G)$ \ts the number of connected components
of~$\ts\Ga_r(G)\ts.$  See~\cite[$\S$2]{Pak01} for cases in which
these functions are known to be~$1$.

\smallskip

\subsection{Connected components} \label{ss:nielsen-number}
By analogy with group epimorphisms, we prove the
following counting result:

\smallskip

\begin{thm}\label{t:nielsen}
Let $G$ be a permutation group or a black box group,
given by generators, and let $r\ge4$ be given in unary.
Then $\nu_r$ and $\nu_r^\ast$ are in~$\#\cdot\coNP$.
\end{thm}

\begin{proof}
For $G=\{1\}$, both counts are one.  For \ts $G\ne \{1\}$,
let $N$ be the element encoding length, so $|G|\le2^N$; for permutation
groups, $N=O(n\log(n+1))$.
Fix a connected component~$\Om$ of~$\Ga_r(G)$.  It is a Schreier
graph of $\operatorname{SAut}(F_r)$, see \cite[Cor.~1.9]{LP01}.
Let $M:=|\Om|$ and $d=4r(r-1)$, and let $A$ be its adjacency matrix.
If $M=1$, the diameter is zero, so we can assume that $M>1$.

By \cite[Cor.~4.2 and Rem.~5.8]{KKN21},
see also \cite{Nit26}, the least positive eigenvalue
of the Laplacian $dI-A$ is at least $1.37(r-2)/3$ for $r\ge9$.
For $4\le r\le8$, positive lower bounds independent of~$G$ follow from
\cite[Thm~6.1]{Nit22}, \cite[Thm~1]{KNO19} and \cite[Thm~5.9]{KKN21}.
Thus the normalized Laplacian $I-A/d$ has spectral gap $\de\ge c/r$,
for an absolute constant $c>0$.

The standard relation between spectral gap and diameter now gives
$$
\diam(\Om) \, = \, O\big(\de^{-1}\log(2M)\big)
\, = \, O\big(r^2(N+1)\big),
$$
since \ts $M\le |G|^r\le2^{rN}$.  The graph~$\Ga_r(G)$ need not be connected;
the argument applies separately to each connected component.  Since $\operatorname{SAut}(F_r)$ has
index two, one coordinate inversion followed by a path within a component
suffices whenever two Nielsen-equivalent tuples lie in different components.
The same polynomial bound therefore holds for full Nielsen equivalence.

Membership in $\GEN_r(G)$ is in~$\P$ for permutation groups,
by part~{\small $(iii)$} of Lemma~\ref{l:Sims}.
For black box groups, represent tuple entries by bounded programs
from the input generators.  Generation is in~$\NP$: certify that
every input generator lies in the subgroup generated by the tuple,
using part~{\small $(ii)$} of Lemma~\ref{l:bb-management}.
The diameter bound makes both equivalence
relations $\NP$ predicates: supply a polynomial-length sequence of
moves and compare its final values with the target tuple.
Now Lemma~\ref{l:equivalence-counting} completes the proof.
\end{proof}

\smallskip

\subsection{Counting $T$-systems}\label{ss:nielsen-T-systems}
The \defn{$T_r$-systems} of~$G$ are the orbits on
$\GEN_r(G)$ under the commuting actions of
$\operatorname{Aut}(G)$ and $\operatorname{Aut}(F_r)$, by postcomposition
and precomposition, respectively.  Write $\tau_r(G)$ for their number;
see e.g.\ \cite[$\S$2]{Pak01} for details and further references.
Using the automorphism verification in Remark~\ref{r:group-sharpP}
and part~{\small $(v)$} of Lemma~\ref{l:bb-management},
we obtain the following result.

\smallskip

\begin{cor}\label{c:tsystems}
Under the assumptions of Theorem~\ref{t:nielsen}, we have \.
$\tau_r(G)\in\#\cdot\coNP$ \. for permutation groups.  Similarly,
we have \ts $\tau_r(G)\in\#\cdot\coAM$ \ts for black box groups
with unique encodings.
\end{cor}

\begin{proof}
An equivalence certificate consists of the images of the generators under
an automorphism of~$G$ and a polynomial-length Nielsen path after applying it.
Verification is in~$\NP$ for permutation groups and in~$\AM$ for black box
groups with unique encodings.  Apply Lemma~\ref{l:equivalence-counting}.
\end{proof}

\medskip

\section{What is positive counting?}\label{s:positive}

\subsection{Rational formulas}\label{ss:positive-rational}
Arguably, there are other natural complexity classes which describe
``manifestly positive'' combinatorial formulas.\footnote{In a combinatorial
context, this informal notion was first introduced by Knutson--Tao \cite{KT03}.
See also \cite{Knu22} for a recent survey.}  One possible answer is the
class
\begin{equation}\label{eq:SP-FP}
\frac{\SP}{\FP_{>0}} \ := \ \big\{ \. f/g \ : \ f \in \SP, \. g \in \FP, \. g>0,
\ \text{$f(x)/g(x)\in\nn$ for all $x$} \.\big\}\ts.
\end{equation}
This class is convenient because, e.g., for permutation groups given by generators,
the Frobenius formula \eqref{eq:intro-conj-classes}
implies that the number of conjugacy classes \ts $k(G)\in \SP/\FP_{>0}$.
The following example gives an obstruction to such formulas.

\smallskip

\begin{prop}\label{p:Ham-quotient}
Let \ts $\xi(G)$ \ts be the number of isomorphism classes of induced Hamiltonian subgraphs
of a simple graph~$G$, as in~$\S$\ref{ss:intro-Ham}.  Then we have:
$$
\xi \, \in \,  \frac{\SP}{\SP_{>0}} \quad  \ \Longrightarrow \quad \ \NP\. \subseteq \. \CEP\ts,
$$
where \. $\SP/\SP_{>0}$ \. is defined by analogy with \eqref{eq:SP-FP}.  \end{prop}

\begin{proof}
Let \ts $\xi=f/g$ \ts for some \ts $f,g\in\SP$ \ts with \ts $g>0$.
For a connected $n$-vertex graph~$G$, \ts $n\ge4$, let \ts $X=X(G)$
be the graph constructed in the proof of Theorem~\ref{t:nonisom-Ham}.
By~\eqref{eq:Ham-type-count}, we have:
\[
(n-2)\cdot g(X)\. - \. f(X) \ = \
\begin{cases}
0,& \ \text{if \. $G$ \. is Hamiltonian},\\
g(X),& \ \text{otherwise}.
\end{cases}
\]
The LHS is a $\GapP$ function.  Since $g(X)>0$, the RHS shows that
Hamiltonicity on connected graphs is in~$\CEP$.
By $\NP$-completeness, this gives the result.
\end{proof}

\smallskip

\subsection{More general positive formulas}\label{ss:positive-gen}
Our next result shows that $\xi$ is in two large classes of rational formulas.
The first is \ts $(\#\cdot \NP)/\FP_{>0}$ \ts defined by analogy with~\eqref{eq:SP-FP}.
Note that this class is not easily comparable with \ts $\# \cdot \coNP$.\footnote{On
the one hand, we have $\#\cdot \NP \subseteq \#\cdot \coNP$.   On the other,
$\#\cdot\coNP\subseteq (\#\cdot \NP)/\FP_{>0}$ \ts is equivalent to \ts $\NP=\coNP$.
Indeed, for every function \ts $f\in (\#\cdot \NP)/\FP_{>0}$, the problem $[f>^?0]$
is in~$\NP$.}
The second is a new class \. $\Sigma_{\mathbb N}(\SP/\SP_{>0})$ \. defined
as the class of nonnegative integer-valued functions of the form
\[
f(x) \, = \, \sum_{y\in\{0,1\}^{p(|x|)}}\frac{g(x,y)}{h(x,y)},
\]
where $p$ is a polynomial, $g,h\in\SP$, and $h(x,y)>0$ \ts for all \ts $x,y$.
Only the total sum is required to be an integer;
the individual summands may be rational.
This class is a form of rational weighted counting, cf.~\cite{CSW20}.

\smallskip

\begin{prop} \label{p:Ham-two-classes}
For the function $\xi(G)$ defined above, we have:
$$
\xi \, \in \, \frac{\#\cdot \NP}{\FP_{>0}} \qquad \text{and} \qquad
\xi \, \in \, \Sigma_{\mathbb N} \, \frac{\SP}{\SP_{>0}}\..
$$
\end{prop}

\begin{proof}
For the first assertion, let $G=(V,E)$ be a graph on $n$ vertices. Denote by $\cX_G$ the set
of all labeled Hamiltonian graphs on subsets of~$[n]$ which are
isomorphic to induced subgraphs of~$G$.  The group $S_n$ acts by
relabeling, so Burnside's lemma \eqref{eq:intro-Burn} gives
\[
\xi(G) \, = \, \frac{\be(G)}{n!}\,, \quad \text{where} \quad
\be(G) \, := \, \#\bigl\{\. (\pi,H)\in S_n\times \cX_G \ :\ \pi(H)=H\.\bigr\} \. \in \. \#\cdot \NP\ts.
\]
Indeed, an induced embedding into~$G$ and a Hamiltonian cycle certify
membership in~$\cX_G$, and \ts $\pi(H)=H$ \ts can be checked in polynomial time.

For the second part, let $c(H)$ be the number of Hamiltonian cycles of~$H$,
and let $e_G(H)$ be the number of induced embeddings of~$H$ into~$G$.
Then:
\[
\xi(G) \ = \
\sum_{\substack{S\subseteq V(G)\\
C\in\operatorname{HamCycle}(G|_S)}}
\frac{|\operatorname{Aut}(G|_S)|}
     {c(G|_S)\,e_G(G|_S)}\..
\]
Indeed, an isomorphism type~$H$ occurring on $m$ vertex subsets
has $e_G(H)=m|\operatorname{Aut}(H)|$ and contributes $mc(H)$
summands, whose sum is~$1$.
The summation condition is polynomial-time decidable, and the numerator
and denominator are $\SP$ functions, with positive denominator on this domain.
Assigning numerator~$0$ and denominator~$1$ to invalid encodings gives
the required form.
\end{proof}

{\small
\begin{rem}
The proof of the proposition extends to a
general inclusion of complexity classes:
\begin{equation}\label{eq:positive-class-inclusion}
\frac{\#\cdot\NP}{\FP_{>0}}
\ \subseteq\ \Sigma_{\mathbb N} \, \frac{\SP}{\SP_{>0}}\..
\end{equation}
 We leave the proof to the reader.
\end{rem}
}
\medskip

{\small

\section{Final remarks}\label{s:finrem}

\subsection{Conjugacy classes}\label{ss:finrem-conj-classes}
Closed formulas for the number of conjugacy classes do exist in special cases.
For the symmetric group,
we have \ts  $k(S_n)=p(n)$, the number of integer partitions
of~$n$. Note that $p(n)\in \FP$ for $n$ in unary, see e.g.~\cite[$\S$2.5]{Pak18}.
Similarly, there are explicit generating functions due to Macdonald and Wall
for the number of conjugacy classes of standard classical groups, see e.g.\
\cite[$\S$7.5]{DLO25}.

On the other hand, determining the number  \ts $f_n(q):=k(U_n(q))$ \ts
of conjugacy classes of the \defn{unitriangular group} \ts $U_n(q)$ \ts
is notoriously difficult.\footnote{This is a group of upper
triangular matrices over~$\fq$ with ones on the diagonal.}
Famously, \emph{Higman's conjecture} \cite{Hig60},
on polynomiality of $f_n(q)$ for every fixed~$n$, remains wide open.
See \cite{HP11,OV15,PS15} for results on the number of conjugacy
classes in more general families of $p$-groups, and for further references.

\subsection{Related counting problems}\label{ss:finrem-rel}
Arvind and Vinodchandran~\cite{AV00} study $\NP$ problems whose
nonempty witness sets form subgroups or cosets in efficiently
represented group families with unique encodings.
Under their hypotheses, the corresponding $\SP$ functions belong
to~$\FP^{\AM}$, and cannot be $\SP$-complete unless $\PH$ collapses.

Rossmann~\cite[Prop.~D]{Ros22} proves $\NP$-hardness for computing
the bivariate polynomial recording conjugacy classes by size in
graphical groups over finite fields.
His question on the total class-counting polynomial
\cite[Question~1.9]{Ros22} is answered by Carnevale, Prosperi and
Rossmann~\cite[Thm~A]{CPR26}, who prove $\NP$-hardness even for
computing its degree.
Computing its coefficient list is $\SP$-hard, and evaluating it at
any fixed odd prime is $\SP$-complete, under polynomial-time
Turing reductions~\cite[Cor.~7.3]{Pak26}.

\subsection{Involution principle}\label{ss:finrem-IP}
The \emph{involution principle} is a celebrated method for constructing
iterative partition bijections by simulating the steps of algebraic proofs
\cite{GM81}.  We outline its connections with orbit counting and search problems.

Let the infinite dihedral group \ts
$D_\infty=\<\al,\be\>=\zz_2\ast\zz_2$ \ts act on
$X=X_+\sqcup X_-\subseteq\{0,1\}^n$, with polynomial-time membership
and sign tests, and with the involutions $\al,\be$ given by circuits.
Following~\cite[$\S$8.4]{Pak06}, suppose that they reverse signs away
from their fixed points and that
$\Fix(\al)\cup\Fix(\be)\subseteq X_+$.
The involution principle gives a bijection
$\phi:\Fix(\al)\to\Fix(\be)$: each point is paired with the unique
$\be$-fixed point in its Schreier-graph component, and common fixed
points are mapped to themselves.

Computing this prescribed partner $\phi(x)$ is possible in polynomial
space and is $\PSPACE$-hard, by reduction from \ts {\sc Other End of This Line}
\cite[Thm~2.2]{GPS13}.  Indeed, subdivide each directed edge of such an
instance, give the old vertices positive signs and the new vertices negative
signs, and pair each new vertex with its tail under~$\be$ and its head
under~$\al$, fixing all unpaired vertices.  Then $\phi$ sends the
distinguished source to the sink of its directed path.

A related task is to find \emph{any other} degree-one vertex, given one
such vertex in a succinct undirected graph of maximum degree two.
When circuits list each vertex's neighbors, this problem is
$\PPA$-complete~\cite{B+98}; the answer need not belong to the same
component.\footnote{Je\v{r}\'abek gives a reduction from {\sc LONELY}
to a version with two edge colors in the following answer to the first author's question:
\ts \href{https://cstheory.stackexchange.com/a/57136/16704}{cstheory.stackexchange.com/a/57136/16704}\ts.}
This general endpoint problem does not impose the sign conditions above.

For the counting analogue, let {\sc AllLonely} count the unmatched
vertices of a succinct partial matching on $\ts \{0,1\}^n$, $n\ge 1$, and note
that this count is even.  By~\cite[Thm~8.7.1 and $\S$8.8]{IP22},
there is an oracle~$A$ such that
\[
\frac{\text{\sc AllLonely}^A}{2}\. \notin \. \SP^A\ts.
\]
Clearly, $\text{\sc AllLonely}^A \in \SP^A$ \ts for every oracle~$A$,
since being unmatched is locally checkable.  This gives an oracle separation,
while Theorem~\ref{t:succinct-orbits} gives a conditional nonmembership result
without an oracle.

\subsection{Canonical forms}\label{ss:finrem-canonical}
Canonical forms provide a particularly direct interpretation of quotient counts: if an equivalence relation admits a polynomial-time canonical form, then its equivalence classes can be identified with their canonical representatives.  This raises the general question of when an efficiently decidable equivalence relation admits such a form.

This question was studied systematically by Blass and Gurevich~\cite{BG84a,BG84b} 
and, more recently, by Fortnow and Grochow~\cite{FG11}.  
In the notation of~\cite{FG11}, one has
\[
   \mathrm{LexEq}\subseteq \mathrm{CF}\subseteq
   \mathrm{Ker}\subseteq \mathrm{PEq},
\]
where $\mathrm{PEq}$ consists of polynomial-time decidable equivalence
relations, $\mathrm{Ker}$ consists of those having a polynomial-time
complete invariant, $\mathrm{CF}$ consists of those having a
polynomial-time canonical form, and $\mathrm{LexEq}$ requires the
lexicographically first representative.  Blass and Gurevich showed that
the lexicographically first representative of every relation in
$\mathrm{PEq}$ can be computed in $\FP^{\NP}$, but polynomial-time
canonization appears substantially stronger.  In particular,
Fortnow and Grochow Fortnow and Grochow~\cite[Cor.~4.4]{FG11}, proved that
\[
   \mathrm{CF}=\mathrm{PEq}
   \quad\Longrightarrow\quad
   \NP=\UP=\RP
   \quad\text{and}\quad
   \PH=\BPP.
\]

For the $\NP$ analogue relevant to Main Lemma~~\ref{l:equivalence-counting}, 
the obstruction is even
sharper.  Every $\NP$-decidable equivalence relation has a
polynomial-time canonical form if and only if $\P=\NP$.  Indeed, the
forward implication follows by encoding an $\NP$ language as one
nontrivial equivalence class together with singleton classes, while the
reverse implication follows by computing the lexicographically first
representative.  Thus the use of least representatives in
the lemma should not be viewed as concealing a general efficient
canonization procedure.

\vskip.5cm

\subsection*{Acknowledgements}
We are grateful to Robert Andrews, Swee Hong Chan, Hong Chen, Christian Ikenmeyer,
Colleen Robichaux, Zach Slonim and Daniel Soskin for interesting conversations and
helpful remarks.
The first author is especially grateful to Laci Babai, Gene Cooperman and Alex Lubotzky
with whom he collaborated some decades ago, and learned some elements of
probabilistic and computational group theory in the process.
Special thanks to Josh Grochow for many helpful comments on the draft of the paper, 
and to Emil Je\v{r}\'abek for answering the first author's
question on {\tt CSTheory.StackExchange}.

\vskip.5cm

\subsection*{AI declaration}
Work on this paper began a while ago, so most of the results were obtained before the AI era.
When preparing the final version, we employed AI for light proofreading, reference
searches and help in organizing the complexity upper bounds.  The paper remains almost
completely human.  Whether this is a good thing or not we leave unresolved.
}

\end{document}